\documentclass[superscriptaddress, floatfix, reprint]{revtex4-2}
\setcitestyle{super,open={},close={}}

\usepackage{hyperref, graphicx, xspace}
\hypersetup{hidelinks, allcolors=black, colorlinks=true}
\usepackage{dcolumn}
\usepackage{multirow}
\usepackage{tabularx}
\usepackage{scalerel}
\usepackage{mathtools}
\usepackage{amsmath}
\usepackage{physics, bm}
\usepackage{algorithm, algpseudocode}
\usepackage[version=4]{mhchem}
\usepackage{xr}
\usepackage{cleveref}
\usepackage{glossaries}
\usepackage{xr-hyper}
\usepackage{amsfonts}
\usepackage{siunitx}
\usepackage{xcolor}
\makeatletter
\AtBeginDocument{%
  \def\p@subsubsection{\thesection\,}%
  \renewcommand{\subsubsection}{%
    \@startsection{subsubsection}{3}{\z@}%
      {.8cm \@plus1ex \@minus .2ex}{.5cm}%
      {\normalfont\small\bfseries\centering}%
  }%
}
\makeatother

\makeatletter
\newcommand*{\addFileDependency}[1]{
  \typeout{(#1)}
  \@addtofilelist{#1}
  \IfFileExists{#1}{}{\typeout{No file #1.}}
}
\makeatother

\begin{document}

\title{Periodic Multiconfiguration Self-Consistent Field}
\author{Bhavnesh Jangid}
\affiliation{Department of Chemistry, University of Chicago, Chicago, IL 60637, United States}
\author{Matthew R. Hermes}
\affiliation{Department of Chemistry, University of Chicago, Chicago, IL 60637, United States}
\author{Laura Gagliardi}
\affiliation{Department of Chemistry and Pritzker School of Molecular Engineering, University of Chicago, Chicago, IL 60637, United States}
\email{lgagliardi@uchicago.edu}

\begin{abstract}
  We develop three complementary methods for describing strongly correlated
  electronic states in crystalline materials, periodic multiconfiguration
  self-consistent field ($k$-MCSCF), periodic multiconfiguration pair-density
  functional theory ($k$-MC-PDFT), and periodic atomic valence active space
  ($k$-AVAS).
  In $k$-MCSCF, we self-consistently optimize the configuration-interaction
  coefficients and complex Bloch orbitals on uniform Monkhorst--Pack meshes
  while conserving crystal momentum. The implementation couples a
  momentum-adapted direct full configuration interaction solver to a second-order
  co-iterative augmented-Hessian algorithm for orbital optimization.
  We use the resulting multiconfigurational wave functions in $k$-MC-PDFT
  to recover dynamical correlation beyond
  the active space. The $k$-AVAS procedure systematically selects
  chemically motivated active orbitals across the Brillouin zone.
  We use $k$-MCSCF and $k$-MC-PDFT to compute band structures for a
  stretched hydrogen chain and a one-dimensional \ce{[NiO(H2O)4]} chain
  and examine the $k$-mesh dependence of their gaps. For the stretched
  hydrogen chain, $k$-CAS yields a 6.41~eV gap on the sampled mesh,
  whereas PBE predicts metallic behavior. For the \ce{[NiO(H2O)4]}
  chain, the tPBE correction lowers the $k$-CAS gap from 8.38 to
  3.91~eV, bringing it close to the experimental gap of bulk \ce{NiO}.
  For the \ce{[CaCuO2]} sheet, $k$-MC-PDFT
  predicts an indirect band gap of 3.66~eV on the $3\times2\times1$ mesh.
  In a three-dimensional periodic hydrogen cube,
  the $k$-CAS gap of 2.53~eV on the sampled mesh lies within the
  previously reported $GW$ range of 2.5--2.7~eV.
  We also investigate spin--spin correlations in the \ce{CrI2} bilayer.
  These correlations are antiferromagnetic between layers and include both
  ferromagnetic and antiferromagnetic contributions within layers.
\end{abstract}

\maketitle
\vspace{-1cm}

\section{Introduction}

Crystalline materials are central to applications ranging from semiconductor
electronics and photovoltaics\cite{Barrigon2019} to magnetism and catalysis in
transition-metal perovskites\cite{Pena2001} and gas storage in
metal--organic frameworks.\cite{Zhou2012MOF} The interplay between electron
localization and delocalization shapes charge transport, optical response, and
magnetic interactions in these materials. Predicting these properties requires
an electronic-structure method that accounts for electron correlation while
respecting the translational symmetry of the crystal.

Bloch's theorem and Born--von K\'arm\'an boundary conditions allow the
electronic structure of a periodic solid to be described using a primitive
cell and a finite mesh of crystal momenta ($\mathbf{k}$ points).\cite{Bloch1929,Monkhorst1976}
Within this periodic framework, Kohn--Sham density functional theory
(DFT) is widely used to study the electronic structure of crystalline
materials.\cite{Kohn1965}
When several electronic
configurations are nearly degenerate and contribute significantly to the wave
function, a single-determinant description can become qualitatively
unreliable.\cite{Cohen2008} Such strong correlation can influence the electronic
and magnetic properties of materials with open $d$ or $f$ shells, including
transition-metal oxides, magnetic halides, and lanthanide- and
actinide-containing compounds.\cite{jacob2026}
Multiconfigurational electronic-structure methods provide a framework for
describing such states and have been extensively developed for molecular
systems.\cite{Helgaker2000,Szalay2012} However, their application to
crystalline materials has received considerably less attention.

Extending molecular multiconfigurational methods to crystalline materials requires
generating multiconfigurational wave functions that preserve translational
symmetry, recovering dynamical correlation beyond the active space, and
selecting chemically meaningful active spaces across the Brillouin zone.

Previously, several correlated electronic-structure methods were developed for
periodic systems, including single-reference coupled-cluster methods and
approaches for multiconfigurational states.\cite{Ye2026PeriodicReview,Ewing2021PeriodicV2RDM}
Periodic coupled-cluster
methods have been used to calculate ground-state energies and band structures
of solids.\cite{Hirata2004,McClain2017} Booth et al.\ used full configuration
interaction quantum Monte Carlo (FCIQMC) to study crystalline systems in a
fixed orbital basis,\cite{Booth2013} and the density matrix renormalization
group (DMRG) has been applied to strongly correlated periodic model
systems.\cite{Fertitta2014} For localized electronic problems in crystals,
embedding methods treat a selected region at a
multiconfigurational level within a periodic environment.\cite{Kluner2002,Verma2026}
Here, we are interested in generating periodic multiconfigurational wave
functions that conserve total crystal momentum by optimizing the
configuration-interaction (CI) coefficients and complex Bloch orbitals
self-consistently, as in molecular complete active space
self-consistent-field (CASSCF) theory.

In the CASSCF formulation, all configurations generated by distributing the
active electrons among the active orbitals are included. The core orbitals remain
doubly occupied, and the virtual orbitals remain unoccupied.\cite{Roos1980} In a crystal, the CI
expansion can involve orbitals at different $\mathbf{k}$ points subject to
conservation of total crystal momentum, while the orbital rotations act
within each $\mathbf{k}$ point. Because the CI expansion draws on active orbitals across the $\mathbf{k}$-point
mesh, finer sampling enlarges the active space for a given set of active bands.
Although CASSCF is size extensive~\cite{Bartlett1989} when the active space
grows consistently with the number of sampled $\mathbf{k}$ points while
preserving the character of the active orbitals. The combinatorial growth
of the configuration space limits the active-space sizes and $\mathbf{k}$-point
meshes accessible with deterministic full configuration interaction
(FCI).\cite{KnowlesHandy1984,Olsen1988}

Approximate solvers offer a route to larger active spaces. DMRG represents the wave function
as a matrix product state whose accuracy is
controlled by the bond dimension,\cite{White1992,White1999} and FCIQMC samples
the wave function using signed walkers on Slater determinants.\cite{Booth2009}
These solvers have enabled calculations with active spaces of approximately
100 spatial orbitals.\cite{Hachmann2006,Ghanem2019} Localized active-space
(LAS) methods offer an alternative way to reduce the cost of treating large
active spaces by partitioning them into smaller interacting
subspaces.\cite{Hermes2019,King2025}

Even an exact solution within the chosen active space leaves dynamical
correlation involving external orbitals to be recovered. Molecular approaches
based on multiconfigurational references include perturbation
theory,\cite{Park2020} configuration interaction,\cite{Szalay2012} and
coupled-cluster theory.\cite{Evangelista2018}
Multiconfiguration pair-density functional theory
(MC-PDFT)\cite{LiManni2014,jacob2026} evaluates the energy using the electron
density and on-top pair density of a multiconfigurational reference wave
function. These quantities require only the one- and two-body reduced density
matrices, which makes MC-PDFT attractive when obtaining the periodic reference
wave function is already computationally demanding.

The quality of the multiconfigurational reference also depends on which bands
are selected for the active space. For molecular systems, the
atomic valence active space (AVAS) procedure of Sayfutyarova et
al.\cite{Sayfutyarova2017} identifies active orbitals by projecting mean-field
orbitals onto a chosen set of atomic valence orbitals. In a periodic system,
applying the projection at each $\mathbf{k}$ point provides a way to select
bands according to their chemical character across the Brillouin zone.

With chemically motivated active bands, periodic MCSCF can be used to study
how strong correlation affects band gaps, band dispersion, magnetic
interactions, and metal--insulator transitions. It can also serve as a
benchmark for more approximate methods such as LAS.

In this work, we extend multiconfigurational methods to periodic systems by
addressing three problems. We develop periodic multiconfiguration
self-consistent-field theory ($k$-MCSCF) to generate multiconfigurational wave
functions that conserve total crystal momentum, $k$-MC-PDFT to recover
dynamical correlation beyond the active space, and $k$-AVAS to select
chemically meaningful active bands across the Brillouin zone.

For the implementation of $k$-MCSCF, we combine a momentum-adapted direct FCI solver
with a periodic formulation of the one-step co-iterative augmented-Hessian
orbital optimizer.\cite{KnowlesHandy1984,Olsen1988,SunYangChan2017,SunCIAH}
To the best of our knowledge, this is the first periodic CASSCF implementation
that optimizes both the CI coefficients and complex Bloch orbitals explicitly
on uniform Monkhorst--Pack meshes. The orbital optimizer takes the one- and
two-body reduced density matrices from the active-space solver, so the same
formulation can be used with FCI and DMRG. We implement pure and hybrid on-top
functionals in $k$-MC-PDFT to recover dynamical correlation from the resulting
multiconfigurational references and use $k$-AVAS to construct the initial
active spaces.

Next, we present the theoretical framework for $k$-CASSCF, $k$-MC-PDFT,
and $k$-AVAS, followed by implementation and computational details. We
demonstrate these methods through band-structure calculations for a stretched
hydrogen chain, a one-dimensional \ce{[NiO(H2O)4]} chain, a two-dimensional
\ce{[CaCuO2]} sheet, and three-dimensional body-centered cubic atomic
hydrogen. In periodic systems, convergence with respect to the active space,
one-particle basis, and supercell size or $\mathbf{k}$-point mesh must be
considered together with the accuracy of the correlation
treatment.\cite{Ye2026PeriodicReview} We examine how strong and dynamical
correlation affect electron-addition and electron-removal energies, band
dispersion, and fundamental band gaps, and how the gaps vary with
$\mathbf{k}$-point sampling. Finally, we combine $k$-MCSCF with DMRG
to investigate intra- and interlayer magnetic interactions through spin--spin
correlation functions in a \ce{CrI2} bilayer with 40 active orbitals.

\section{Theory}
\subsection{Notation, basis, and electronic integrals}
\label{sec:periodic_notation}
  Indices $\mu$ and $\nu$ label crystalline atomic orbitals, while $p,q,r,s$
  label general orbitals. Indices $i,j$ denote inactive orbitals, $t,u,v,w$
  active orbitals, and $a,b$ virtual orbitals; $\sigma,\tau$ label spin.
  In a periodic crystal, orbitals are grouped into bands, each spanning the
  crystal momenta in the Brillouin zone. An orbital specified by a band index
  and a crystal momentum, such as $p\mathbf{k}_p$, is called a Bloch orbital.

  The electronic structure of a periodic system can be represented equivalently
  in real and reciprocal space.  The primitive lattice vectors
  $\{\mathbf a_\alpha\}$ in real space and $\{\mathbf b_\alpha\}$ in reciprocal
  space form dual bases satisfying
  $\mathbf a_\alpha\cdot\mathbf b_\beta=2\pi\delta_{\alpha\beta}$.  We denote
  translations of the real and reciprocal lattices by $\mathbf R$ and $\mathbf G$,
  respectively.  Consequently, crystal momenta $\mathbf k$ and
  $\mathbf k+\mathbf G$ are equivalent, and each can be represented by a point in
  the first Brillouin zone, the Wigner--Seitz cell of the reciprocal lattice.

  In practice, the Brillouin zone is sampled using a finite set of $\mathbf k$-points.  A uniform $N_1\times N_2\times N_3$ Monkhorst--Pack
  mesh\cite{Monkhorst1976} contains $N_k=N_1N_2N_3$ momenta defined by
  \begin{equation}
    \mathbf{k}_{\mathbf{n}}
    = \sum_{\alpha=1}^{3}
      \frac{n_{\alpha}}{N_{\alpha}}\mathbf{b}_{\alpha},
    \qquad 0\leq n_{\alpha}<N_{\alpha}
    \label{eq:kmesh}
  \end{equation}
  
  These momenta are those allowed by Born--von K\'arm\'an (BvK) boundary
  conditions on the corresponding real-space supercell, whose lattice vectors
  are $N_\alpha\mathbf a_\alpha$ and which contains $N_k$ primitive cells.  Thus,
  increasing the number of points along a reciprocal-lattice direction is
  equivalent to enlarging the BvK supercell along the associated real-space
  direction and gives finer sampling of the Brillouin zone.
  
  In this work, we express the one-particle basis using crystalline
  Gaussian-type orbitals (GTOs).  Alternative representations employ plane waves
  or numerical atomic orbitals.\cite{Kresse1996PlaneWaves,Soler2002NAO}  Given a
  localized, contracted GTO $\chi_{\mu\mathbf R}$ in cell $\mathbf R$, the
  corresponding crystalline Gaussian orbital with crystal momentum $\mathbf k$ is
  constructed by a Bloch sum over the primitive-cell lattice translations within
  the BvK supercell,

  \begin{equation}
    \label{eq:bloch_ao}
    \phi_{\mu\mathbf{k}}(\mathbf{r})
    = \frac{1}{\sqrt{N_k}} \sum_{\mathbf{R}}
      e^{i\mathbf{k}\cdot\mathbf{R}}
      \chi_{\mu\mathbf{R}}(\mathbf{r}).
  \end{equation}
  The factor $1/\sqrt{N_k}$ normalizes
  the Fourier transform over the $N_k$ cells of the BvK
  supercell.\cite{Lippert1997,McClain2017,Sun2017}

  Bloch's theorem\cite{Bloch1929} gives the transformation of this orbital
  under a lattice translation by $\mathbf R'$ as
  \begin{equation}
    \label{eq:bloch_ao_translation}
    \phi_{\mu\mathbf{k}}(\mathbf{r}+\mathbf{R}')
    = e^{i\mathbf{k}\cdot\mathbf{R}'}
      \phi_{\mu\mathbf{k}}(\mathbf{r}).
  \end{equation}

  The crystalline AOs are evaluated on a uniform real-space grid in the
  primitive cell, with fast Fourier transforms connecting real- and
  reciprocal-space grids.\cite{McClain2017}

  To retain a definite crystal momentum, each crystalline molecular orbital is
  expanded in the crystalline GTO basis at the same $\mathbf k$-point:
  \begin{equation}
    \label{eq:bloch_mo}
    \psi_{p\mathbf{k}}(\mathbf{r})
    =\sum_{\mu}C_{\mu p}(\mathbf{k})\phi_{\mu\mathbf{k}}(\mathbf{r})
  \end{equation}
  where $\mathbf C(\mathbf k)$ is the molecular-orbital coefficient matrix.


  Next, we review the construction of the one- and two-electron integrals that specify the
  electronic Hamiltonian (Sec.~\ref{sec:kmcscf_problem}) and their
  crystal-momentum selection rules. These integrals are evaluated with existing
  PySCF routines (Sec.~\ref{sec:computational_details}) and are summarized here
  for completeness. Crystal-momentum conservation makes the one-electron
  matrix block diagonal, $h_{\mu\nu}(\mathbf k,\mathbf k')=
  \delta_{\mathbf k\mathbf k'}h_{\mu\nu}(\mathbf k)$, with crystalline AO matrix
  elements
  \begin{equation}
  h_{\mu\nu}(\mathbf k)
  =\mel{\phi_{\mu\mathbf k}}
  {-\frac{1}{2}\nabla^2+\hat v_{\mathrm{eN}}}
  {\phi_{\nu\mathbf k}}
  \label{eq:one_e_integral}
  \end{equation}

  Here, $-\frac{1}{2}\nabla^2$ is the kinetic-energy operator, and
  $\hat v_{\mathrm{eN}}$ is the periodic electron--nuclear attraction operator.
  Details of the overlap and one-electron integral evaluation in the
  crystalline AO basis can be found in Ref.~\citenum{McClain2017}.

  The two-electron integrals in the crystalline MO basis are
  \begin{align}
  &(p\mathbf{k}_p,q\mathbf{k}_q|r\mathbf{k}_r,s\mathbf{k}_s)
  \nonumber\\
  &\quad=\iint_{\Omega_{\mathrm{BvK}}}
  \psi_{p\mathbf{k}_p}^{*}(\mathbf r_1)
  \psi_{q\mathbf{k}_q}(\mathbf r_1)\nonumber\\
  &\qquad\quad\times v_{\mathrm{PBC}}(\mathbf r_1-\mathbf r_2)\nonumber\\
  &\qquad\quad\times
  \psi_{r\mathbf{k}_r}^{*}(\mathbf r_2)
  \psi_{s\mathbf{k}_s}(\mathbf r_2)
  d\mathbf r_1d\mathbf r_2
  \label{eq:periodic_eri}
  \end{align}
  where $\Omega_{\mathrm{BvK}}$ is the BvK supercell volume and
  $v_{\mathrm{PBC}}$ is the periodic Coulomb kernel. Crystal-momentum
  conservation makes this tensor block sparse: its elements vanish unless
  $\mathbf k_p+\mathbf k_r-\mathbf k_q-\mathbf k_s=\mathbf G$.

  Two-electron integrals are evaluated using Gaussian density fitting (GDF),
  which expands orbital-pair densities in an auxiliary basis of Bloch-summed
  atom-centered Gaussian functions. The ERIs are constructed from three-center
  Coulomb integrals and the auxiliary Coulomb metric, avoiding direct
  four-center integration.\cite{Sun2017}

  As an alternative to an all-electron treatment, the core electrons can be
  replaced by pseudopotentials.  For that case, $\hat v_{\mathrm{eN}}$ in
  Eq.~\eqref{eq:one_e_integral} is replaced by the corresponding electron--ion
  pseudopotential operator.  In this work, we use norm-conserving
  Goedecker--Teter--Hutter (GTH) pseudopotentials with optimized Gaussian basis
  sets to describe the valence electrons.\cite{Goedecker1996,Hartwigsen1998,VandeVondele2007}

\subsection{Periodic MCSCF ($k$-MCSCF) variational problem}
\label{sec:kmcscf_problem}
  We formulate $k$-MCSCF by simultaneously optimizing the CI coefficients and orbital
  rotations that preserve crystal momentum. We focus on the complete active
  space case. In the expressions below, repeated orbital, momentum, and spin indices are
  summed according to the Einstein convention.
  In the orthonormal Bloch orbital basis, the electronic Hamiltonian in
  second quantization is given by
  \begin{equation}
  \hat H=h_{p\mathbf k_p}^{q\mathbf k_q}\hat E_{q\mathbf k_q}^{p\mathbf k_p}
  +\frac{1}{2}v_{p\mathbf k_p r\mathbf k_r}^{q\mathbf k_q s\mathbf k_s}
  \hat e_{q\mathbf k_q s\mathbf k_s}^{p\mathbf k_p r\mathbf k_r}
  +E_{\mathrm{nuc}}
  \label{eq:periodic_hamiltonian}
  \end{equation}

  Here, $h_{p\mathbf k_p}^{q\mathbf k_q}$ is a one-electron integral,
  $v_{p\mathbf k_p r\mathbf k_r}^{q\mathbf k_q s\mathbf k_s}
  \equiv(p\mathbf k_p,q\mathbf k_q|r\mathbf k_r,s\mathbf k_s)$ is a two-electron
  integral, and $E_{\mathrm{nuc}}$ is the nuclear--nuclear repulsion energy of the
  BvK supercell.  The spin-summed one- and two-body unitary-group generators are
  defined using the creation and annihilation operators
  $\hat a_{p\mathbf k\sigma}^{\dagger}$ and $\hat a_{p\mathbf k\sigma}$,
  respectively:
  \begin{align}
  \hat E_{q\mathbf k_q}^{p\mathbf k_p}
  &=\hat a_{p\mathbf k_p\sigma}^{\dagger}
    \hat a_{q\mathbf k_q\sigma},
  \label{eq:periodic_one_body_generator}\\
  \hat e_{q\mathbf k_q s\mathbf k_s}^{p\mathbf k_p r\mathbf k_r}
  &=\hat E_{q\mathbf k_q}^{p\mathbf k_p}
    \hat E_{s\mathbf k_s}^{r\mathbf k_r}
    -\delta_{q\mathbf k_q}^{r\mathbf k_r}
      \hat E_{s\mathbf k_s}^{p\mathbf k_p}
  \label{eq:periodic_two_body_generator}
  \end{align}

  In $k$-CASSCF, the orbitals at each $\mathbf k$-point are divided into inactive,
  active, and virtual subspaces, whose dimensions are the same at every $\mathbf k$-point. Inactive orbitals are doubly occupied, virtual
  orbitals are unoccupied, and the active electrons are distributed among the
  active orbitals across the full $\mathbf k$-point mesh.

\begin{figure}[tbp]
    \centering
    \includegraphics[width=0.85\linewidth]{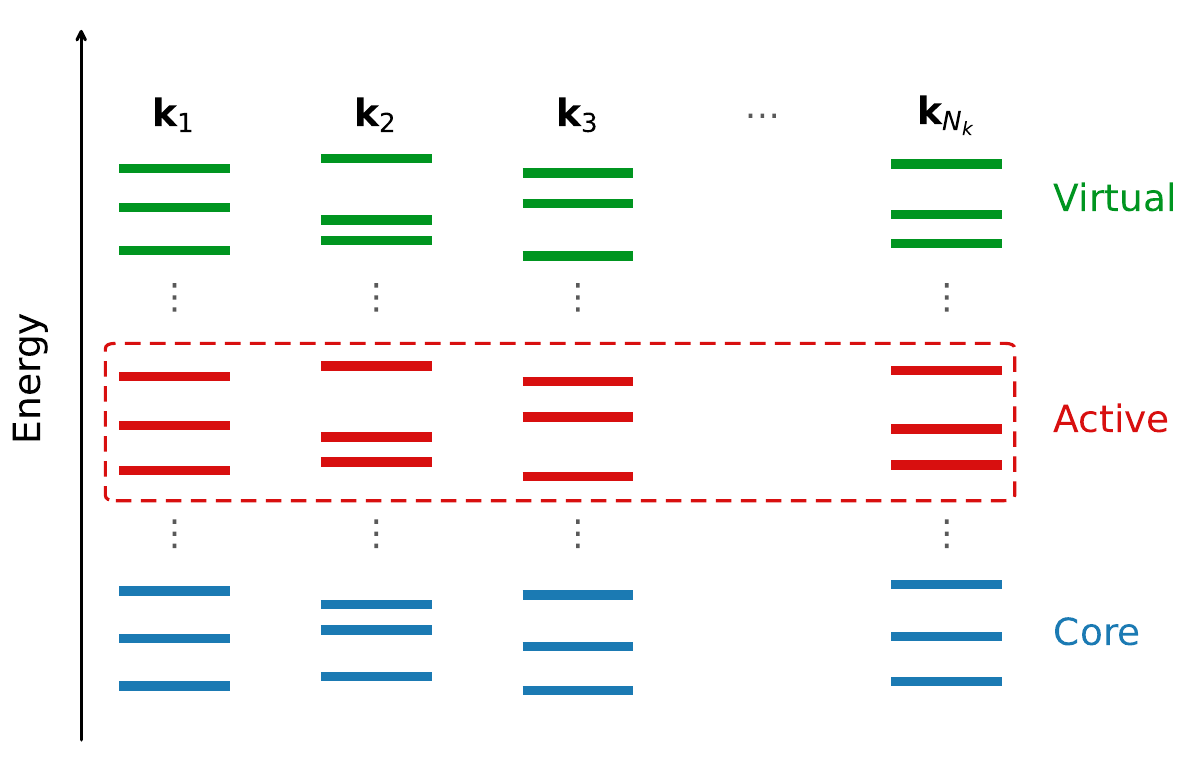}
    \caption{Schematic orbital partition across the sampled crystal momenta.}
    \label{fig:active_space_parametrization}
  \end{figure}

  We specify the active space per primitive cell as
  $\mathrm{CAS}(n_{\mathrm{act}},m_{\mathrm{act}})$, with $n_{\mathrm{act}}$ active
  electrons on average per primitive cell and $m_{\mathrm{act}}$ active spatial
  orbitals. With $m_{\mathrm{act}}$ active Bloch orbitals at each of the $N_k$
  sampled $\mathbf k$-points, the active space of the BvK supercell is
  $\mathrm{CAS}(N_{\mathrm{act}},M_{\mathrm{act}})$, where
  $N_{\mathrm{act}}=N_k n_{\mathrm{act}}$ and
  $M_{\mathrm{act}}=N_k m_{\mathrm{act}}$. Figure~\ref{fig:active_space_parametrization}
  illustrates this orbital partition across the sampled momenta.

  For a given set of orbitals, the wave function can therefore be written as
  \begin{align}
  \ket{\Psi_{k\text{-CAS}}^{\mathbf K}}
  &=\ket{\Psi_{\mathrm{act}}^{\mathbf K_{\mathrm{act}}}}
    \mathbin{\wedge}
    \ket{\Psi_{\mathrm{core}}^{\mathbf K_{\mathrm{core}}}}
  \label{eq:kcas_core_factorization}
  \end{align}

  Here, $\wedge$ denotes the normalized antisymmetrized product, and the total
  crystal momentum satisfies
  \begin{equation}
  \mathbf K\equiv\mathbf K_{\mathrm{act}}+\mathbf K_{\mathrm{core}}
  \pmod{\mathbf G}.
  \label{eq:kcas_momentum_partition}
  \end{equation}
  The inactive determinant carries the fixed momentum
  \begin{equation}
  \mathbf K_{\mathrm{core}}
  \equiv 2\sum_{\mathbf k}n_{\mathrm{core}}(\mathbf k)\mathbf k
  \pmod{\mathbf G},
  \label{eq:inactive_momentum}
  \end{equation}
  where $n_{\mathrm{core}}(\mathbf k)$ is the number of inactive spatial orbitals
  at $\mathbf k$. Thus, for a target total momentum $\mathbf K$, the active-space
  configurations are restricted to the sector
  $\mathbf K_{\mathrm{act}}\equiv\mathbf K-\mathbf K_{\mathrm{core}}
  \pmod{\mathbf G}$. For the unshifted uniform mesh defined above, an equal
  number of inactive orbitals at every $\mathbf k$ gives
  $\mathbf K_{\mathrm{core}}\equiv\mathbf 0$, so the active-space factor carries
  the total momentum.


  The expectation value of $\hat H$ gives the total energy of the BvK supercell;
  division by $N_k$ gives the energy per primitive cell.  For the $k$-CASSCF wave
  function, the evaluation of this expectation value can be simplified by contracting
  the doubly occupied inactive orbitals. This gives the effective electronic
  Hamiltonian passed to the active-space solver,

  \begin{align}
  \hat H_{k-\mathrm{CAS}}
  &=E_{\mathrm{core}}
  +\bqty{h^{\mathrm{eff}}}_{u\mathbf k_u}^{v\mathbf k_v}
    \hat E_{v\mathbf k_v}^{u\mathbf k_u}
  \nonumber\\
  &\quad+\frac{1}{2}
    v_{u\mathbf k_u w\mathbf k_w}^{v\mathbf k_v x\mathbf k_x}
    \left(
    \hat E_{v\mathbf k_v}^{u\mathbf k_u}
    \hat E_{x\mathbf k_x}^{w\mathbf k_w}
    -\delta_{v\mathbf k_v}^{w\mathbf k_w}
      \hat E_{x\mathbf k_x}^{u\mathbf k_u}
    \right)
  \label{eq:cas_hamiltonian}
  \end{align}
  where, for a closed-shell inactive space,
  \begin{align}
  E_{\mathrm{core}}
  &=2\delta_{i'\mathbf k_{i'}}^{i\mathbf k_i}
    h_{i\mathbf k_i}^{i'\mathbf k_{i'}}
  \nonumber\\
  &\quad+\delta_{i'\mathbf k_{i'}}^{i\mathbf k_i}
    \delta_{j'\mathbf k_{j'}}^{j\mathbf k_j}
    \left(
    2v_{i\mathbf k_i j\mathbf k_j}^{i'\mathbf k_{i'}j'\mathbf k_{j'}}
    -v_{i\mathbf k_i j\mathbf k_j}^{j'\mathbf k_{j'}i'\mathbf k_{i'}}
    \right)
  \label{eq:core_energy}\\
  \bqty{h^{\mathrm{eff}}}_{u\mathbf k_u}^{v\mathbf k_v}
  &=h_{u\mathbf k_u}^{v\mathbf k_v}
  +\delta_{i'\mathbf k_{i'}}^{i\mathbf k_i}
    \left(
    2v_{u\mathbf k_u i\mathbf k_i}^{v\mathbf k_v i'\mathbf k_{i'}}
    -v_{u\mathbf k_u i\mathbf k_i}^{i'\mathbf k_{i'}v\mathbf k_v}
    \right)
  \label{eq:effective_h1}
  \end{align}

  The active-space eigenstate, combined with the inactive determinant through
  Eq.~\eqref{eq:kcas_core_factorization}, defines a CAS wave function with total
  crystal momentum $\mathbf K$. To construct the active-space eigenstate in the
  required momentum sector, we use determinants $\ket I$ that are eigenstates of
  lattice translations. Each determinant carries crystal momentum

  \begin{equation}
  \mathbf K_I=\left(\sum_{\ell\in\mathrm{occ}(I)}\mathbf k_{\ell}\right)
  \bmod\mathbf G
  \label{eq:many_body_momentum}
  \end{equation}

  where $\mathrm{occ}(I)$ is the set of occupied active spin orbitals in
  $\ket I$, and $\mathbf k_{\ell}$ is the crystal momentum of spin orbital $\ell$.
  For a target total momentum $\mathbf K$, we retain only basis states satisfying
  $\mathbf K_I=\mathbf K_{\mathrm{act}}$. The corresponding active-space wave
  function is expanded as
  \begin{equation}
  \ket{\Psi_{\mathrm{act}}^{\mathbf K_{\mathrm{act}}}(\mathbf c)}
  =\sum_I c_I\ket I
  \label{eq:kcas_wavefunction}
  \end{equation}

  For fixed orbitals, the CI coefficients $\mathbf c$
  and energy $E_{\mathrm{CAS}}$ are obtained by solving the momentum-adapted full
  configuration interaction ($k$-FCI) problem described in
  Sec.~\ref{sec:kfci_solver}.  The corresponding active-space secular equation is
  \begin{equation}
  \mathbf{H}_{k-\mathrm{CAS}}\mathbf{c}
  =E_{k-\mathrm{CAS}}\mathbf{c}
  \label{eq:cas_secular}
  \end{equation}
  and is solved within the chosen $\mathbf K_{\mathrm{act}}$ sector. As in conventional FCI,
  the configuration space is constructed for a specified particle number and
  either total spin $S$ or spin projection $M_S$.  The $k$-FCI formulation
  additionally resolves the active-space crystal momentum $\mathbf K_{\mathrm{act}}$. Individual
  configurations may redistribute electrons among $\mathbf k$-points, provided
  that their total momentum remains $\mathbf K_{\mathrm{act}}$.

  In addition to the CI coefficients $\mathbf c$, the $k$-CASSCF wave function
  depends on orbital rotations, parameterized by complex anti-Hermitian matrices
  $\bm\kappa(\mathbf k)$:
  \begin{equation}
  \ket{\Psi(\bm{\kappa},\mathbf{c})}
  =e^{\hat\kappa}\ket{\Psi_{k\text{-CAS}}^{\mathbf K}(\mathbf{c})}
  \label{eq:kmcscf_wavefunction}
  \end{equation}
  Using $\hat E_{pq}(\mathbf k)\equiv\hat E_{q\mathbf k}^{p\mathbf k}$ from
  Eq.~\eqref{eq:periodic_one_body_generator}, the corresponding many-electron
  generator is
  \begin{equation}
  \hat\kappa
  =\sum_{\mathbf k}\sum_{p>q}
  \left[
    \kappa_{pq}(\mathbf k)\hat E_{pq}(\mathbf k)
    -\kappa_{pq}^{*}(\mathbf k)\hat E_{qp}(\mathbf k)
  \right]
  \label{eq:orbital_rotation}
  \end{equation}

  The anti-Hermitian condition
  $\kappa_{pq}(\mathbf k)=-\kappa_{qp}^{*}(\mathbf k)$ ensures a unitary
  transformation that preserves orbital orthonormality. Orbital rotations mix only
  orbitals at the same $\mathbf k$-point.
  Only rotations between inactive, active, and virtual subspaces are nonredundant.
  However, the orbital Hessian can couple rotations at different $\mathbf{k}$
  points, as discussed in Sec.~\ref{sec:complex_orbital_optimization}.

  To evaluate the energy for a given set of orbital rotations and normalized CI
  coefficients ($\mathbf c^\dagger\mathbf c=1$), we compute the spin-summed
  one- and two-body reduced density matrices (RDMs)
  \begin{align}
  \gamma_{q\mathbf k_q}^{p\mathbf k_p}
  &=\mel{\Psi(\bm\kappa,\mathbf c)}
          {\hat E_{q\mathbf k_q}^{p\mathbf k_p}}
          {\Psi(\bm\kappa,\mathbf c)}
  \label{eq:one_rdm}\\
  \Gamma_{q\mathbf k_q s\mathbf k_s}^{p\mathbf k_p r\mathbf k_r}
  &=\mel{\Psi(\bm\kappa,\mathbf c)}
          {\hat E_{q\mathbf k_q}^{p\mathbf k_p}
            \hat E_{s\mathbf k_s}^{r\mathbf k_r}
            -\delta_{q\mathbf k_q}^{r\mathbf k_r}
            \hat E_{s\mathbf k_s}^{p\mathbf k_p}}
          {\Psi(\bm\kappa,\mathbf c)}
  \label{eq:two_rdm}
  \end{align}
  The energy per primitive cell is then
  \begin{equation}
  \begin{aligned}
  \mathcal{E}(\bm\kappa,\mathbf c)
  &=\frac{1}{N_k}
  \bigg[
  h_{p\mathbf k_p}^{q\mathbf k_q}
  \gamma_{q\mathbf k_q}^{p\mathbf k_p}+\frac{1}{2}
  v_{p\mathbf k_p r\mathbf k_r}^{q\mathbf k_q s\mathbf k_s}
  \Gamma_{q\mathbf k_q s\mathbf k_s}^{p\mathbf k_p r\mathbf k_r}
  +E_{\mathrm{nuc}}
  \bigg],
  \end{aligned}
  \label{eq:kmcscf_energy}
  \end{equation}
  whose stationary point defines the $k$-MCSCF solution in the selected total
  momentum sector $\mathbf K$.

  To determine the CI and orbital updates simultaneously, we expand the energy
  to second order about the current wave function. Let
  $\mathbf x=(\mathbf x_\kappa,\mathbf x_c)$
  collect the independent (real and imaginary) components of the nonredundant
  orbital rotations and normalization-preserving CI variations. In these coordinates,
  the expansion is
  \begin{equation}
  \mathcal E(\mathbf x)
  =\mathcal E_0+\mathbf G^{\mathsf T}\mathbf x
  +\frac{1}{2}\mathbf x^{\mathsf T}\mathbf H\mathbf x
  +\mathcal O(\|\mathbf x\|^3),
  \label{eq:energy_expansion}
  \end{equation}
  where $\mathbf G$ and $\mathbf H$ are the gradient and Hessian in these
  independent coordinates. Stationarity of the quadratic expansion gives the
  coupled Newton equation,
  \begin{equation}
  \begin{pmatrix}
    \mathbf H_{\kappa\kappa} & \mathbf H_{\kappa c}\\
    \mathbf H_{c\kappa} & \mathbf H_{cc}
  \end{pmatrix}
  \begin{pmatrix}
    \mathbf x_\kappa\\
    \mathbf x_c
  \end{pmatrix}
  =-
  \begin{pmatrix}
    \mathbf G_\kappa\\
    \mathbf G_c
  \end{pmatrix}.
  \label{eq:coupled_newton}
  \end{equation}
  The off-diagonal Hessian blocks couple the CI and orbital responses.
  At convergence, $\mathbf G_c=\mathbf 0$ means that $\mathbf c$ is an eigenvector
  of $\hat H_{k-\mathrm{CAS}}$ [Eq.~\eqref{eq:cas_hamiltonian}] in the active-space
  sector $\mathbf K_{\mathrm{act}}$, and $\mathbf G_\kappa=\mathbf 0$ means that
  the energy is stationary with respect to orbital rotations.
  We next describe the momentum-adapted FCI solver
  (Sec.~\ref{sec:kfci_solver}), the orbital derivatives
  (Sec.~\ref{sec:complex_orbital_optimization}), and their coupled solution using
  the co-iterative augmented-Hessian method~\cite{SunCIAH} (Sec.~\ref{sec:kmcscf_algorithm}).

\subsubsection{Momentum-adapted full configuration interaction ($k$-FCI)}
\label{sec:kfci_solver}

Here, we write $\mathbf K\equiv\mathbf K_{\mathrm{act}}$ for brevity.
To solve the active-space CI problem for fixed orbitals, we implemented a
momentum-adapted direct FCI algorithm following the determinant-based
formulations of Knowles and Handy\cite{KnowlesHandy1984} and
Olsen et al.\cite{Olsen1988} In general, direct FCI avoids constructing
the full Hamiltonian matrix by directly computing sigma vectors,
$\boldsymbol\sigma=\mathbf H_{\mathrm{CAS}}\mathbf c$, used in Davidson iterative
diagonalization\cite{Davidson1975,Olsen1990} to obtain the desired electronic states and their energies.
Adapting this procedure to Bloch orbitals requires additional momentum
bookkeeping and support for complex arithmetic. Furthermore, integrals over
complex Bloch orbitals have fewer symmetries than those over real orbitals.
These adaptations preserve the basic direct FCI procedure while restricting the
CI eigenvalue problem to the chosen momentum sector.

For fixed electron numbers $N_\alpha$ and $N_\beta$, each determinant
$I=(I_\alpha,I_\beta)$ is specified by a pair of $\alpha$- and $\beta$-spin
occupation strings over the active Bloch orbitals. The occupations
$n_{p\mathbf k_p}^{I_\sigma}\in\{0,1\}$ specify each spin string, whose
momentum $\mathbf K_{I_\sigma}$ is evaluated from its occupied orbitals as in
Eq.~\eqref{eq:many_body_momentum}. The determinant space
$\mathcal D_{\mathbf K}$ contains all pairs satisfying
\begin{equation}
\begin{aligned}
 N_\sigma
 &=\sum_{p\mathbf k_p}n_{p\mathbf k_p}^{I_\sigma},
 \\
 \mathbf K_I
 &\equiv\mathbf K_{I_\alpha}+\mathbf K_{I_\beta}
 \equiv\mathbf K\pmod{\mathbf G}.
\end{aligned}
 \label{eq:momentum_determinant_constraints}
\end{equation}
Here, $\mathbf k_p$ denotes the crystal momentum of a single Bloch
orbital, whereas uppercase $\mathbf K$ denotes the total crystal momentum of a
determinant [Eq.~\eqref{eq:many_body_momentum}].
Only the sum of the two string momenta is fixed; all compatible pairs are
included in the target sector.

Each allowed string pair $I=(I_\alpha,I_\beta)$ has a CI coefficient
$c_I^{\mathbf K}$. The coefficients form blocks pairing $\alpha$ strings of
momentum $\mathbf Q$ with $\beta$ strings of momentum $\mathbf K-\mathbf Q$,
modulo $\mathbf G$. Writing $\mathcal N_\sigma(\mathbf Q)$ for the number of
$N_\sigma$-electron strings with momentum $\mathbf Q$, the total number of
coefficients is
\begin{equation}
 \mathcal N_{\mathbf K}
 =\sum_{\mathbf Q}\mathcal N_\alpha(\mathbf Q)
  \mathcal N_\beta(\mathbf K-\mathbf Q).
 \label{eq:momentum_fci_dimension}
\end{equation}
When the momentum sectors have comparable dimension, $\mathcal N_{\mathbf K}$
is approximately $1/N_k$ of the full determinant space, so restricting the
calculation to a single sector reduces the CI-vector storage and
determinant-dependent Davidson operations by roughly a factor of $N_k$.
The computational cost and memory requirements of the $k$-FCI solver are
analyzed in the Supporting Information.

To construct the sigma vector in the target momentum sector, we use a link
table to track the determinant transitions generated by
$\hat E_{q\mathbf k_q}^{p\mathbf k_p}$. Each link records the destination
determinant and the fermionic sign. A link
$q\mathbf k_q\rightarrow p\mathbf k_p$ changes the determinant momentum by
$\mathbf k_p-\mathbf k_q$.

The one-electron contribution uses links within the target momentum sector,
while the two-electron contribution can pass through an intermediate sector.
\begin{subequations}
\label{eq:momentum_sigma}
\begin{equation}
 \sigma_I^{\mathbf K}
 =\sigma_{1,I}^{\mathbf K}+\sigma_{2,I}^{\mathbf K},
 \label{eq:momentum_sigma_total}
\end{equation}
\begin{equation}
 \sigma_{1,I}^{\mathbf K}
 =\bqty{h^{\mathrm{eff}}}_{p\mathbf k_p}^{q\mathbf k_q}
   \mel{I^{\mathbf K}}{\hat E_{q\mathbf k_q}^{p\mathbf k_p}}{J^{\mathbf K}}
   c_J^{\mathbf K},
 \label{eq:momentum_sigma_one_body}
\end{equation}
\begin{equation}
\begin{aligned}
 \sigma_{2,I}^{\mathbf K}
 &=\frac{1}{2}v_{p\mathbf k_p r\mathbf k_r}^{q\mathbf k_q s\mathbf k_s}\\
 &\quad\times\Bigl[
   \mel{I^{\mathbf K}}
       {\hat E_{q\mathbf k_q}^{p\mathbf k_p}
        \hat E_{s\mathbf k_s}^{r\mathbf k_r}}
       {J^{\mathbf K}}\\
 &\qquad-\delta_{q\mathbf k_q}^{r\mathbf k_r}
   \mel{I^{\mathbf K}}{\hat E_{s\mathbf k_s}^{p\mathbf k_p}}{J^{\mathbf K}}
   \Bigr]c_J^{\mathbf K}.
\end{aligned}
 \label{eq:momentum_sigma_two_body}
\end{equation}
\end{subequations}
The one-electron contribution $\boldsymbol\sigma_1^{\mathbf K}$ is constructed
by contracting the effective one-electron integrals and trial CI coefficients
with links connecting determinants within the target $\mathbf K$ sector.
To evaluate the product of excitation operators in
Eq.~\eqref{eq:momentum_sigma_two_body}, we insert a resolution of the identity
over intermediate determinants between them. The rightmost operator changes
the momentum from $\mathbf K$ to $\mathbf K'$, while the second operator
returns the result to the target sector. We represent each one-body transition
by the link tensor
\begin{equation}
\begin{aligned}
 X_{q\mathbf k_q,IL}^{p\mathbf k_p}(\mathbf K,\mathbf K')
 &=\mel{I^{\mathbf K}}
       {\hat E_{q\mathbf k_q}^{p\mathbf k_p}}
       {L^{\mathbf K'}}
 \\
 \mathbf K'&\equiv\mathbf K+\mathbf k_r-\mathbf k_s\\
 &\equiv\mathbf K-\mathbf k_p+\mathbf k_q\pmod{\mathbf G}
\end{aligned}
 \label{eq:cross_block_link}
\end{equation}
The intermediate determinants $L\in\mathcal D_{\mathbf K'}$ have the same
spin-resolved electron numbers as the target determinants. They provide the
intermediate states needed for the contraction, while the trial CI coefficients
remain indexed by $\mathcal D_{\mathbf K}$. The matrix-element combination in
Eq.~\eqref{eq:momentum_sigma_two_body} is therefore represented by the
two-electron coupling
\begin{equation}
\begin{aligned}
 X_{q\mathbf k_q s\mathbf k_s,IJ}^{p\mathbf k_p r\mathbf k_r}(\mathbf K)
 &=X_{q\mathbf k_q,IL}^{p\mathbf k_p}(\mathbf K,\mathbf K')
  X_{s\mathbf k_s,LJ}^{r\mathbf k_r}(\mathbf K',\mathbf K)
 \\
 &\quad-\delta_{q\mathbf k_q}^{r\mathbf k_r}
  X_{s\mathbf k_s,IJ}^{p\mathbf k_p}(\mathbf K,\mathbf K)
\end{aligned}
 \label{eq:downfolded_two_body_link}
\end{equation}
where $L$ is summed over $\mathcal D_{\mathbf K'}$, with $\mathbf K'$ fixed by
the momentum transfer for each set of orbital labels. The two-electron
contribution can be evaluated by first contracting the link associated with the
initial excitation with the trial CI coefficients, followed by contraction with the integrals and the
remaining link; the Kronecker-delta term is evaluated through a one-body link.

The resulting sigma vectors are used to iteratively determine the CI
eigenvectors and energies with the Davidson algorithm.\cite{Davidson1975}
The Davidson iteration uses either diagonal or $p$-space
preconditioning.\cite{Olsen1990}

As a reference for the momentum-adapted solver, we also implemented a general
complex FCI solver that uses the active Bloch orbitals without explicitly
partitioning the determinant space into total crystal-momentum sectors.
The formulation and implementation details are given in the
General complex direct-FCI implementation section of the Supporting
Information.

\subsubsection{Orbital gradient and Hessian--vector product}
  \label{sec:complex_orbital_optimization}

  The CI solution provides the one- and two-body RDMs used to evaluate the orbital
  derivatives of the energy $\mathcal E$ [Eq.~\eqref{eq:kmcscf_energy}] at the
  current orbitals. The CI coefficients are held fixed in these derivatives.
  Following Eq.~\eqref{eq:orbital_rotation}, each nonredundant rotation mixes
  orbitals from different inactive, active, and virtual subspaces at the same
  $\mathbf k$-point. The coordinate vector $\mathbf x_\kappa$ collects
  the real and imaginary parts of all independent complex orbital rotations,
  as in Eq.~\eqref{eq:energy_expansion}.

  The orbital gradient is the first derivative of the energy $\mathcal E$ with
  respect to these coordinates,
  \begin{equation}
  \mathbf G_\kappa
  =\left.
    \frac{\partial\mathcal E}
        {\partial\mathbf x_\kappa}
    \right|_{\bm\kappa=0}.
  \label{eq:orbital_gradient_definition}
  \end{equation}
  With the vector of orbital rotation generators
  $\hat{\mathbf T}_\kappa=\partial\hat\kappa/\partial\mathbf x_\kappa$
  obtained from Eq.~\eqref{eq:orbital_rotation}, the orbital gradient is
  \begin{equation}
  \mathbf G_\kappa
  =\frac{1}{N_k}\mel{\Psi}{
    [\hat H,\hat{\mathbf T}_\kappa]}{\Psi}.
  \label{eq:orbital_gradient}
  \end{equation}
  Evaluating the above commutators gives the orbital gradient in terms of the anti-Hermitian
  part of the generalized Fock matrix, $\mathbf F(\mathbf k)$, constructed by
  contracting the one- and two-electron integrals with the RDMs. Explicit
  momentum-resolved expressions for the generalized Fock matrix and orbital
  gradient are given in the Supporting Information.

  The orbital Hessian is the matrix of second derivatives of the energy
  $\mathcal E$ with respect to the orbital rotation coordinates $\mathbf x_\kappa$,
  \begin{equation}
  \mathbf H_{\kappa\kappa}
  =\left.
    \frac{\partial^2\mathcal E}
        {\partial\mathbf x_\kappa\,\partial\mathbf x_\kappa^{\mathsf T}}
    \right|_{\bm\kappa=0}.
  \label{eq:orbital_hessian_definition}
  \end{equation}
  Using the same orbital rotation generators, the Hessian can be written as the
  symmetrized double commutator,
  \begin{equation}
  \mathbf H_{\kappa\kappa}
  =\frac{1}{2N_k}\left[
    \mel{\Psi}{
    [[\hat H,\hat{\mathbf T}_\kappa],
      \hat{\mathbf T}_\kappa^{\mathsf T}]}{\Psi}
    +\mathrm{H.c.}\right].
  \label{eq:orbital_hessian_commutator}
  \end{equation}
  The nested commutators are evaluated componentwise
  over the generator vectors; their expectation values are real, so this
  Hermitian conjugation is equivalent to transposing the orbital-coordinate indices.
  For a trial orbital displacement $\mathbf x_\kappa$, the first-order change in
  the orbital gradient is
  \begin{equation}
  \mathbf y_\kappa=\mathbf H_{\kappa\kappa}\mathbf x_\kappa.
  \label{eq:orbital_hvp}
  \end{equation}
  The orbital Hessian is real-linear in the complex amplitudes and generally
  fails complex linearity because it couples the displacement to its conjugate.
  Packing the pairs of real coordinates in $\mathbf x_\kappa$ and
  $\mathbf y_\kappa$ into complex vectors $\mathbf z$ and $\mathbf w$ gives
  \begin{equation}
  \begin{pmatrix}
    \mathbf A & \mathbf B\\
    \mathbf B^* & \mathbf A^*
  \end{pmatrix}
  \begin{pmatrix}\mathbf z\\\mathbf z^*\end{pmatrix}
  =\begin{pmatrix}\mathbf w\\\mathbf w^*\end{pmatrix}.
  \end{equation}
  Since $(i\mathbf z)^*=-i\mathbf z^*$, the first row gives
  $\mathbf w(i\mathbf z)-i\mathbf w(\mathbf z)=-2i\mathbf B\mathbf z^*$.
  Therefore, complex linearity holds only if $\mathbf B=0$.
  Although each rotation acts within one momentum block, the Hessian couples
  rotations at different $\mathbf k$-points through the two-electron interaction.
  A rotation at $\mathbf k'$ can therefore change the gradient at $\mathbf k$,
  and the orbital updates must be determined together.

  To retain this coupling across $\mathbf k$-points, we evaluate the
  Hessian--vector product directly using the momentum-resolved contractions given
  in the Supporting Information. The one-step $k$-MCSCF optimization uses this
  fixed-CI Hessian--vector product and incorporates CI relaxation through updates
  to the orbital gradient.

\subsubsection{One-step $k$-MCSCF optimization with CIAH}
\label{sec:kmcscf_algorithm}

In the one-step procedure, we optimize the energy $\mathcal E$ by using its local
quadratic expansion to determine coupled orbital and CI updates
[Eq.~\eqref{eq:coupled_newton}].
We follow the one-step MCSCF formulation and use the co-iterative augmented-Hessian (CIAH) method of Sun et al.\cite{SunYangChan2017} for orbital
optimization.\cite{SunCIAH} The periodic implementation combines complex
orbital rotations within each $\mathbf k$ block with CI updates in the selected
total-momentum sector.
Within each macroiteration, CIAH microiterations accumulate orbital steps and
update the CI response approximately. At the end of the macroiteration, the
accumulated rotation is applied to the orbitals and a converged $k$-CASCI
solution is obtained.

On rearranging the orbital part of Eq.~\eqref{eq:coupled_newton}, we obtain
$\mathbf H_{\kappa\kappa}\mathbf x_\kappa=-\widetilde{\mathbf G}_\kappa$,
where the CI-corrected orbital gradient is given by
\begin{equation}
 \widetilde{\mathbf G}_\kappa
 =\mathbf G_\kappa+\mathbf H_{\kappa c}\mathbf x_c.
 \label{eq:ci_dressed_orbital_gradient}
\end{equation}
Here $\mathbf x_c$ is the CI displacement in the independent coordinates of
Eq.~\eqref{eq:coupled_newton}. The correction is incorporated implicitly by
evaluating the orbital gradient with RDMs from the approximately updated CI
wave function.

As in molecular one-step CASSCF, we update the CI wave function approximately
using the first-order change in the active-space Hamiltonian induced by the
accumulated orbital rotation. With the current CI vector as the initial guess,
we compute the CI update for the perturbed Hamiltonian with the momentum-adapted
solver. The one- and two-body RDMs of the resulting normalized CI vector update
the orbital gradient, incorporating the CI response before the next fully
converged $k$-CASCI solution. The CI vectors remain in the selected total-momentum
sector, and the RDMs obey the corresponding momentum selection rules
(Sec.~\ref{sec:kfci_solver}).

Using the updated orbital gradient, CIAH obtains the next orbital step from
the augmented-Hessian eigenvalue problem,
\begin{equation}
 \begin{pmatrix}
  0 & \widetilde{\mathbf G}_\kappa^{\mathsf T}\\
  \widetilde{\mathbf G}_\kappa & \mathbf H_{\kappa\kappa}
 \end{pmatrix}
 \begin{pmatrix}1\\ \lambda\mathbf x_\kappa\end{pmatrix}
 =\epsilon
 \begin{pmatrix}1\\ \lambda\mathbf x_\kappa\end{pmatrix}.
 \label{eq:ciah}
\end{equation}
The lower row is a shifted Newton equation for the scaled displacement
$\lambda\mathbf x_\kappa$, with the eigenvalue $\epsilon$ setting the shift.
We select the lowest root with a nonzero first component and normalize its
eigenvector so that this component is unity. The factor $\lambda\geq1$ limits
the orbital step size. Within each macroiteration, we hold the fixed-CI Hessian
constant, apply it via Eq.~\eqref{eq:orbital_hvp}, and include CI relaxation
through gradient updates. We follow PySCF's CIAH procedure for small orbital steps
and approximate gradient updates with periodic explicit evaluations.\cite{SunCIAH}

At the end of macroiteration $m$, the accumulated anti-Hermitian rotation
updates the orbitals as
\begin{equation}
 \mathbf C^{(m+1)}(\mathbf k)
 =\mathbf C^{(m)}(\mathbf k)e^{\bm\kappa^{(m)}(\mathbf k)}.
 \label{eq:kmcscf_macroiteration}
\end{equation}
The integrals are then transformed, and a converged $k$-CASCI solution supplies
the CI vector and RDMs for the next macroiteration. We repeat until the energy
change, orbital-gradient norm, CI residual, and RDM change meet their thresholds.

\subsection{$k$-point multiconfiguration pair-density functional theory}
  \label{sec:kmcpdft}

  The $k$-CASSCF wave function accounts for electron
correlation within the active space. However, as in
molecular systems, the inclusion of electron correlation
involving orbitals outside the active space is generally
necessary to obtain quantitative energies. Here, we
extend multiconfiguration pair-density functional theory
(MC-PDFT)\cite{LiManni2014,jacob2026} to periodic systems.
The method uses the one- and two-body reduced density
matrices of the periodic multiconfigurational wave
function to construct the electron density and on-top
pair density. The energy per primitive cell is then
evaluated using an on-top density functional. The
relatively low additional computational cost of MC-PDFT
is particularly attractive for periodic systems, where
the generation of the multiconfigurational reference
wave function is computationally demanding.

The $k$-MC-PDFT energy expression per primitive cell is

\begin{equation}
\begin{aligned}
 E_{k\text{-MC-PDFT}}
 &=\frac{1}{N_k}\Biggl[E_{\mathrm{nuc}}
   +h_{p\mathbf k}^{q\mathbf k}\gamma_{q\mathbf k}^{p\mathbf k}\\
 &\qquad+\frac{1}{2}J_{p\mathbf k}^{q\mathbf k}\gamma_{q\mathbf k}^{p\mathbf k}\Biggr]
   +E_{\mathrm{ot}}[\rho,\Pi].
\end{aligned}
 \label{eq:kmcpdft_energy}
\end{equation}
Here $E_{\mathrm{nuc}}$ is the nuclear repulsion energy of the BvK supercell,
$h_{p\mathbf k}^{q\mathbf k}$ is a matrix element of the usual one-electron Hamiltonian,
and $J_{p\mathbf k}^{q\mathbf k}
(=\sum_{\mathbf k'}\sum_{r,s}
v_{p\mathbf k r\mathbf k'}^{q\mathbf k s\mathbf k'}
\gamma_{s\mathbf k'}^{r\mathbf k'})$ is the Coulomb matrix constructed from
the spin-summed reference 1-RDM. The on-top energy $E_{\mathrm{ot}}$ is
computed from the electron density, the on-top pair density, and quantities
derived from them, such as their gradients, as required by the chosen
local or semilocal on-top functional:

\begin{equation}
  \begin{aligned}
  E_{\mathrm{ot}}[\rho,\Pi]
  &=\int_{\Omega_0}d\mathbf r\,
    \varepsilon_{\mathrm{ot}}\bigl(\rho(\mathbf r),\Pi(\mathbf r)\bigr)\\
  &\simeq\sum_g w_g\,
    \varepsilon_{\mathrm{ot}}\bigl(\rho(\mathbf r_g),\Pi(\mathbf r_g)\bigr).
  \end{aligned}
  \label{eq:periodic_on_top_energy}
\end{equation}

Here $\Omega_0$ is the primitive-cell volume, and $\mathbf r_g$ and $w_g$ are
quadrature points and weights within that cell. The on-top functionals are
obtained by translating Kohn--Sham exchange--correlation functionals into
functionals of the electron density and on-top pair density. Further details
can be found in Refs.~\citenum{LiManni2014,jacob2026}.

Hybrid $k$-MC-PDFT retains a fraction of the nonlocal exchange and correlation
described by the $k$-CASSCF reference and combines it with the on-top functional
contribution. This mixing follows the molecular HMC-PDFT formulation of
Pandharkar et al.~\cite{Pandharkar2020} The hybrid energy per primitive
cell is
\begin{equation}
 E_{k\text{-HMC-PDFT}}
 =\lambda E_{k\text{-CAS}}+(1-\lambda)E_{k\text{-MC-PDFT}},
 \label{eq:periodic_average_hybrid}
\end{equation}
where $\lambda$ is the mixing parameter and $E_{k\text{-CAS}}$ is the
$k$-CASSCF reference energy per primitive cell.

Next, the electron density $\rho$ and on-top pair density $\Pi$ are obtained by
contracting the 1-RDM and 2-RDM, respectively, with Bloch-orbital products
evaluated on the real-space quadrature grid. On this grid, the Bloch orbitals
$\psi_{p\mathbf k}(\mathbf r_g)$ are evaluated without the factor
$1/\sqrt{N_k}$ of Eq.~\eqref{eq:bloch_ao} and are therefore normalized over
the primitive cell. The factors of $1/N_k$ in
Eqs.~\eqref{eq:periodic_grid_density}--\eqref{eq:ontop_connected_grid}
account for this normalization. The spin-resolved and total
electron densities are given by
\begin{equation}
\begin{aligned}
 \rho_{\sigma}
 &=\frac{1}{N_k}\sum_{\mathbf k}
   \psi_{p\mathbf k}^{*}\gamma_{q\mathbf k}^{p\mathbf k,\sigma}
   \psi_{q\mathbf k},\\
 \rho&=\rho_\alpha+\rho_\beta.
\end{aligned}
 \label{eq:periodic_grid_density}
\end{equation}
Here $\gamma_{q\mathbf k}^{p\mathbf k,\sigma}$ is the spin-resolved 1-RDM.
In Eqs.~\eqref{eq:periodic_grid_density} and~\eqref{eq:periodic_grid_ontop},
repeated orbital indices are summed, and the dependence of the densities and
Bloch orbitals on $\mathbf r_g$ is suppressed for brevity. Similarly, the
on-top pair density is obtained from the spin-summed 2-RDM as
\begin{equation}
\begin{aligned}
 \Pi&=\frac{1}{2N_k^2}
 \sum_{\mathbf k_p,\mathbf k_q,\mathbf k_r}
 \psi_{p\mathbf k_p}^{*}\psi_{r\mathbf k_r}^{*}
 \Gamma_{q\mathbf k_q s\mathbf k_s}^{p\mathbf k_p r\mathbf k_r}
 \psi_{q\mathbf k_q}\psi_{s\mathbf k_s}.
\end{aligned}
 \label{eq:periodic_grid_ontop}
\end{equation}

The spin-summed two-body RDM can be expressed as the sum of a contribution
that depends only on the 1-RDM (disconnected part) and the two-body cumulant
$\Lambda$ (connected part). In terms of the spin-summed and spin-resolved 1-RDMs,
the full two-body RDM is
\begin{align}
 \Gamma_{q\mathbf k_q s\mathbf k_s}^{p\mathbf k_p r\mathbf k_r}
 &=\gamma_{q\mathbf k_q}^{p\mathbf k_p}
   \gamma_{s\mathbf k_s}^{r\mathbf k_r}
-\gamma_{s\mathbf k_s}^{p\mathbf k_p,\alpha}
         \gamma_{q\mathbf k_q}^{r\mathbf k_r,\alpha}
 \nonumber\\
 &\quad-\gamma_{s\mathbf k_s}^{p\mathbf k_p,\beta}
         \gamma_{q\mathbf k_q}^{r\mathbf k_r,\beta}
+\Lambda_{q\mathbf k_q s\mathbf k_s}^{p\mathbf k_p r\mathbf k_r}.
 \label{eq:explicit_2rdm_cumulant}
\end{align}

The first three terms constitute the disconnected part, while the cumulant
$\Lambda$ is the connected part. Thus,
\begin{align}
 \Gamma_{q\mathbf k_q s\mathbf k_s}^{p\mathbf k_p r\mathbf k_r}
 &=\Gamma_{q\mathbf k_q s\mathbf k_s}^{p\mathbf k_p r\mathbf k_r,\mathrm{disc}}
   +\Lambda_{q\mathbf k_q s\mathbf k_s}^{p\mathbf k_p r\mathbf k_r},
 \label{eq:rdm_cumulant_partition}\\
 \Pi&=\Pi^{\mathrm{disc}}+\Pi^{\mathrm{conn}}.
 \label{eq:ontop_partition}
\end{align}

The disconnected contribution reduces to
the product of the spin densities,
\begin{equation}
 \Pi^{\mathrm{disc}}=\rho_\alpha\rho_\beta,
 \label{eq:ontop_disconnected_grid}
\end{equation}
as derived in the Disconnected contribution to the periodic on-top pair
density section of the Supporting Information. The connected contribution
is obtained by transforming the two-body cumulant to the real-space grid:
\begin{equation}
 \Pi^{\mathrm{conn}}=\frac{1}{2N_k^2}
   \sum_{\mathbf k_t,\mathbf k_u,\mathbf k_v}
   \psi_{t\mathbf k_t}^{*}\psi_{v\mathbf k_v}^{*}
   \Lambda_{u\mathbf k_u w\mathbf k_w}^{t\mathbf k_t v\mathbf k_v}
   \psi_{u\mathbf k_u}\psi_{w\mathbf k_w}.
 \label{eq:ontop_connected_grid}
\end{equation}
Repeated indices $t,u,v,w$ are summed over active orbitals, and $\mathbf k_w$
is fixed by momentum conservation within the sampled first Brillouin zone.
Only the active-space cumulant is required,
because the doubly occupied inactive orbitals contribute no connected two-body
part.

\subsection{Active-space selection in periodic systems}
\label{sec:kavas}
The selection of an appropriate active space is one of the main challenges in multiconfigurational electronic structure calculations. The active space must include the orbitals responsible for the relevant electronic correlation while remaining computationally tractable. This challenge is particularly important in periodic systems, where the active orbitals must be selected consistently across the sampled $\mathbf k$-points to retain the relevant electronic states throughout the Brillouin zone. Although several approaches have been developed to facilitate active-space selection, identifying an appropriate active space generally requires chemical insight and may involve further assessment and refinement.

In this work, we extend the atomic valence active space (AVAS) method of Sayfutyarova and co-workers\cite{Sayfutyarova2017} to periodic systems. AVAS provides a systematic procedure for constructing an initial active space based on the overlap of mean-field orbitals with a chemically selected set of atomic orbitals. Our periodic extension, denoted $k$-AVAS, applies this procedure at each $\mathbf k$-point while preserving crystal momentum. The resulting orbitals provide a chemically motivated starting point for $k$-MCSCF calculations.

For each selected atomic orbital, we construct its Bloch sum over lattice translations, denoted by $\ket{\phi_{A\mathbf k}}$, where $A$ and $B$ label the selected atomic orbitals in the reference cell. At each $\mathbf k$-point, these functions span the target space $\mathcal T$ onto which the mean-field orbitals are projected. The overlap matrix of the target orbitals is defined as
\begin{equation}
 S_{A\mathbf k}^{B\mathbf k,\mathcal T}
 =\braket{\phi_{A\mathbf k}}{\phi_{B\mathbf k}}.
 \label{eq:kavas_target_overlap}
\end{equation}
The corresponding projector is
\begin{equation}
 \hat P_{\mathcal T}(\mathbf k)
 =\sum_{A,B}\ket{\phi_{A\mathbf k}}
   \bigl(S^{-1}\bigr)_{A\mathbf k}^{B\mathbf k,\mathcal T}
   \bra{\phi_{B\mathbf k}}.
 \label{eq:kavas_projector}
\end{equation}

Using the crystalline atomic orbitals $\phi_{\mu\mathbf k}$ and molecular orbital coefficients $C_{\mu p}(\mathbf k)$, we evaluate the overlap between the target orbitals and the computational AO basis as
\begin{equation}
 S_{A\mathbf k}^{\mu\mathbf k,\mathcal T,\mathrm{AO}}
 =\braket{\phi_{A\mathbf k}}{\phi_{\mu\mathbf k}}.
 \label{eq:kavas_target_ao_overlap}
\end{equation}
The corresponding overlap with the mean-field molecular orbitals is
\begin{equation}
 B_{A\mathbf k}^{p\mathbf k}
 =S_{A\mathbf k}^{\mu\mathbf k,\mathcal T,\mathrm{AO}}C_{\mu p}(\mathbf k).
 \label{eq:kavas_target_mo_overlap}
\end{equation}

The matrix elements of the projector in the mean-field MO basis are
\begin{equation}
 Q_{p\mathbf k}^{q\mathbf k}
 =\mel{\psi_{p\mathbf k}}{\hat P_{\mathcal T}(\mathbf k)}
                          {\psi_{q\mathbf k}},
 \label{eq:kavas_projector_mo_definition}
\end{equation}
which can be evaluated as
\begin{equation}
 Q_{p\mathbf k}^{q\mathbf k}
 =\sum_{A,B}(B_{A\mathbf k}^{p\mathbf k})^*
  \bigl(S^{-1}\bigr)_{A\mathbf k}^{B\mathbf k,\mathcal T}
  B_{B\mathbf k}^{q\mathbf k}.
 \label{eq:kavas_projected_overlap}
\end{equation}
To identify orbitals with significant target character while preserving
the occupied and virtual subspaces, we diagonalize the corresponding
blocks of this Hermitian matrix separately at each $\mathbf k$-point.
The resulting eigenvalues range from zero to one and quantify the overlap of each rotated orbital with the target space.

Denoting the original occupied and virtual mean-field orbitals by $i,j$ and $a,b$, respectively, and the rotated orbitals by $m,n$, the two eigenvalue problems are

\begin{equation}
 Q_{i\mathbf k}^{j\mathbf k}U_{j\mathbf k}^{m\mathbf k,\mathrm o}
 =w_{m\mathbf k}^{\mathrm o}U_{i\mathbf k}^{m\mathbf k,\mathrm o}.
 \label{eq:kavas_block_diagonalization}
\end{equation}
\begin{equation}
 Q_{a\mathbf k}^{b\mathbf k}U_{b\mathbf k}^{n\mathbf k,\mathrm v}
 =w_{n\mathbf k}^{\mathrm v}U_{a\mathbf k}^{n\mathbf k,\mathrm v}.
 \label{eq:kavas_virtual_diagonalization}
\end{equation}
The corresponding rotated orbitals are
\begin{equation}
 \ket{\widetilde\psi_{m\mathbf k}^{\mathrm o}}
 =\ket{\psi_{i\mathbf k}}U_{i\mathbf k}^{m\mathbf k,\mathrm o}.
 \label{eq:kavas_rotated_orbitals}
\end{equation}
\begin{equation}
 \ket{\widetilde\psi_{n\mathbf k}^{\mathrm v}}
 =\ket{\psi_{a\mathbf k}}U_{a\mathbf k}^{n\mathbf k,\mathrm v}.
 \label{eq:kavas_rotated_virtual_orbitals}
\end{equation}

For a specified threshold $\tau$, rotated occupied and virtual orbitals with projection weights greater than $\tau$ are included in the active space. The remaining occupied orbitals form the inactive space, while the remaining virtual orbitals constitute the external space. For a closed-shell reference, the unitary rotations within the occupied and virtual subspaces leave the mean-field density and energy unchanged. In periodic calculations, it is necessary to retain the same number of active bands at every $\mathbf k$-point. This can be achieved by adjusting the selection threshold or retaining a fixed number of orbitals with the largest projection weights, ensuring a uniform active-space dimension across the $\mathbf k$-point mesh. For open-shell systems, the active space is constructed using the individual spin components of restricted or unrestricted mean-field references, following the molecular AVAS procedure.\cite{Sayfutyarova2017}

\section{Computational setup}
\label{sec:computational_details}
We implemented $k$-FCI, $k$-CASSCF, $k$-MC-PDFT, and $k$-AVAS in
\texttt{mrh} (commit \texttt{942791b4}), an extension to
PySCF\cite{Sun2020PySCF,Sun2026PySCF}
(v2.14.0, commit \texttt{94d4dc83}).
Electronic Hamiltonians and mean-field reference states were computed
using PySCF's periodic electronic-structure routines, with
Libcint\cite{Sun2024Libcint} (v6.1.3, commit \texttt{c72d3066}) for
integral evaluation and Libxc\cite{Lehtola2018Libxc}
(v7.1.2, commit \texttt{f1eb21e8}) for exchange--correlation functional
evaluation. We used \texttt{Block2} for DMRG calculations.\cite{block2}
The computational scaling and memory requirements of this
implementation are given in the Computational cost and memory requirements
section of the Supporting Information.

Gaussian basis sets were used throughout this work. Core electrons were
either treated explicitly in all-electron calculations or represented by
norm-conserving GTH pseudopotentials with corresponding valence basis
sets.\cite{Goedecker1996,Hartwigsen1998,VandeVondele2007}
Two-electron integrals were evaluated
using periodic Gaussian density fitting (GDF) with appropriate
auxiliary basis sets.\cite{Sun2017} Brillouin-zone sampling used 
uniform Monkhorst--Pack $\mathbf{k}$-point meshes.\cite{Monkhorst1976}
The active spaces, largest $\mathbf{k}$-point meshes, and basis sets used
for all systems are summarized in Table~\ref{tab:computational_parameters}.
Other system-specific settings are described in the corresponding results
subsections. The crystal structures used in this work are provided in the
Supporting Information.

\begin{table*}[tb]
  \centering
  \caption{Computational parameters for the systems studied in this work.
    Active spaces are given per unit cell as CAS($n_{\mathrm{act}}$e,%
    $m_{\mathrm{act}}$o); the active space on a mesh of $N_k$ points is
    CAS($N_kn_{\mathrm{act}}$e,$N_km_{\mathrm{act}}$o). The cc-pV$n$Z basis sets were used
    in all-electron calculations, and the GTH basis sets were used with
    GTH-PADE pseudopotentials. For the hydrogen chain, FCI was used as the
    active-space solver for meshes up to $1\times1\times8$ and DMRG for the
    $1\times1\times16$ mesh. DMRG was also used
    for the \ce{CrI2} bilayer.}
  \label{tab:computational_parameters}
  \begin{tabular*}{\textwidth}{@{\extracolsep{\fill}}cllll@{}}
    \hline\hline
    SN & System
      & \begin{tabular}[b]{@{}l@{}}Active space\\ (per unit cell)\end{tabular}
      & \begin{tabular}[b]{@{}l@{}}Largest\\ $\mathbf{k}$-mesh\end{tabular}
      & Basis \\
    \hline
    1 & Stretched H chain & \begin{tabular}[t]{@{}l@{}}CAS(2e,2o)\\ H $1s$\end{tabular}
      & $1\times1\times16$ & cc-pVTZ \\
    2 & \ce{[NiO(H2O)4]} chain & \begin{tabular}[t]{@{}l@{}}CAS(2e,2o)\\
          Ni $3d_{z^2}$, $3d_{x^2-y^2}$\end{tabular}
      & $8\times1\times1$
      & \begin{tabular}[t]{@{}l@{}}GTH-SZV-MOLOPT-SR (Ni)\\
          GTH-SZV (O, H)\end{tabular} \\
    3 & \ce{[CaCuO2]} sheet & \begin{tabular}[t]{@{}l@{}}CAS(5e,3o)\\
          Cu $3d_{x^2-y^2}$, O $2p_\sigma$\end{tabular}
      & $3\times2\times1$
      & \begin{tabular}[t]{@{}l@{}}GTH-SZV-MOLOPT-SR (Ca, Cu)\\
          GTH-SZV-MOLOPT (O)\end{tabular} \\
    4 & 3D H cube (BCC) & \begin{tabular}[t]{@{}l@{}}CAS(2e,2o)\\ H $1s$\end{tabular}
      & $2\times2\times2$ & cc-pVDZ \\
    5 & \ce{CrI2} bilayer & \begin{tabular}[t]{@{}l@{}}CAS(8e,10o)\\ Cr $3d$\end{tabular}
      & $2\times2\times1$ & GTH-DZVP-MOLOPT-SR \\
    \hline\hline
  \end{tabular*}
\end{table*}

The initial guess orbitals for the $k$-CASSCF calculations were selected using $k$-AVAS. 
The $k$-MC-PDFT energies were evaluated using the
translated PBE (tPBE) on-top functional,\cite{Perdew1996PBE,LiManni2014}
with numerical integration over the primitive cell using atom-centered
Becke grids.\cite{Becke1988} In the following, $k$-MC-PDFT calculations with
the tPBE on-top functional are denoted $k$-tPBE.

Note that the finite $\mathbf{k}$-point sampling introduces finite-size errors in the
calculated energies and band gaps. No finite-size correction was applied
to the $k$-MCSCF energies in the present work; the Coulomb and exchange
matrices were constructed with the \texttt{exxdiv=None} option in PySCF.

\section{Results and discussion}
\label{sec:results}

\subsection{Band structure calculations}
\label{sec:band_structure}
We computed the band structure of several systems. The procedure starts by optimizing
the orbitals
of the neutral $N$-electron ground state using $k$-CASSCF
on the selected $k$-point mesh. These orbitals are then used for the
$k$-CASCI calculations for the
$(N-1)$- and $(N+1)$-electron states in different total
crystal-momentum sectors.

The valence and conduction band energies are obtained
from total-energy differences corresponding to electron
removal and addition, respectively. At the $k$-CAS level,
these energies are $E_N-E_{N-1}(\mathbf K)$ and
$E_{N+1}(\mathbf K)-E_N$, where the energies refer to
the BvK supercell. When the active space
does not include all occupied orbitals, we employ
$k$-MC-PDFT to account for correlation beyond the
active space.

The fundamental band gap is calculated as the
difference between the conduction-band minimum (CBM)
and valence-band maximum (VBM) over the sampled
momenta:
\begin{equation}
E_g = E_{\mathrm{CBM}}-E_{\mathrm{VBM}}.
\label{eq:band_gap}
\end{equation}

For comparison, we also computed mean-field band
structures using Hartree--Fock (HF) theory and
Kohn--Sham density functional theory (DFT) with
PBE\cite{Perdew1996PBE} and screened hybrid
HSE06\cite{Heyd2003HSE,Krukau2006HSE} functionals.
Note that, for the mean-field methods, the band energies were taken
directly from the orbital eigenvalues, following Koopmans' theorem.\cite{Koopmans1934}

\subsubsection{Stretched hydrogen chain}
\label{sec:results_hchain}
As a first band-structure application, we considered a stretched, equally spaced hydrogen chain, a
standard model for investigating strong electron
correlation in periodic systems.\cite{Hachmann2006,Motta2017HydrogenChain,King2025}
As the H--H separation increases, the overlap between
neighboring atomic orbitals decreases and the
multiconfigurational character of the electronic wave
function becomes increasingly important. This system
therefore provides a useful benchmark for assessing the
ability of $k$-CASSCF to describe correlated electronic
states and the corresponding electron-removal and
electron-addition energies.

The hydrogen chain was modeled along the $z$ direction
using a two-atom unit cell with an H--H separation of
1.5~\AA. A vacuum spacing of 20~\AA{} was introduced
in both transverse directions to separate neighboring
chains. We employed the all-electron cc-pVTZ basis set
with the cc-pVTZ-JKFIT auxiliary basis and
$1\times1\times n_k$ meshes, with
$n_k=1,3,5,7,$ and $8$. The active space contained
two electrons in two H $1s$ orbitals per unit cell,
corresponding to $2n_k$ electrons in $2n_k$ active
orbitals for the neutral system. Using the optimized
$k$-CASSCF orbitals, we calculated the three lowest
electron-removal and electron-addition states in each
total crystal-momentum sector with fixed-orbital
$k$-CASCI. For comparison, we also performed HF,
PBE, and HSE06 calculations using the same geometry
and basis set on a $1\times1\times8$ mesh.


\begin{table}[htbp]
  \centering
  \caption{Hydrogen-chain band edges and gaps (in eV) computed with HF, PBE, HSE06, and $k$-CAS.
        Calculations use the cc-pVTZ basis and a $1\times1\times8$ $k$-point mesh.}
  \label{tab:hchain_methods}
  \begin{tabular*}{\columnwidth}{@{\extracolsep{\fill}}lrrr@{}}
    \hline\hline
    Method & VBM & CBM & $E_g$ \\
    \hline
    HSE06 & $-6.62$ & $-6.33$ & $0.28$ \\
    PBE & $-6.28$ & $-6.36$ & $-0.08$ \\
    HF & $-6.81$ & $-3.65$ & $3.16$ \\
    $k$-CAS & $-7.90$ & $-1.49$ & $6.41$ \\
    \hline\hline
  \end{tabular*}
\end{table}

\begin{figure*}[tb]
  \centering
  \begin{minipage}{0.49\textwidth}
    \centering
    \includegraphics[width=\linewidth]{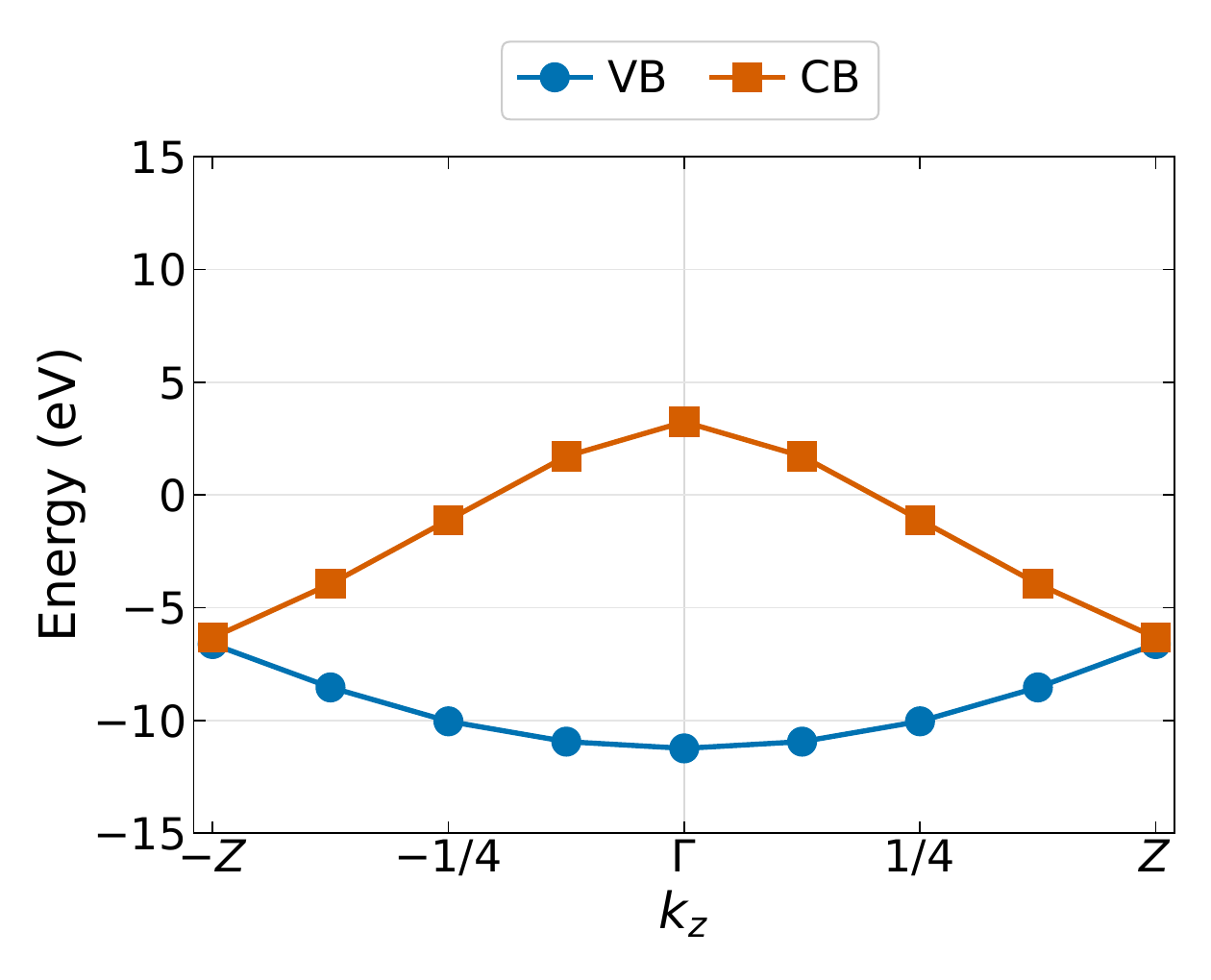}
    \par (a)
  \end{minipage}\hfill
  \begin{minipage}{0.49\textwidth}
    \centering
    \includegraphics[width=\linewidth]{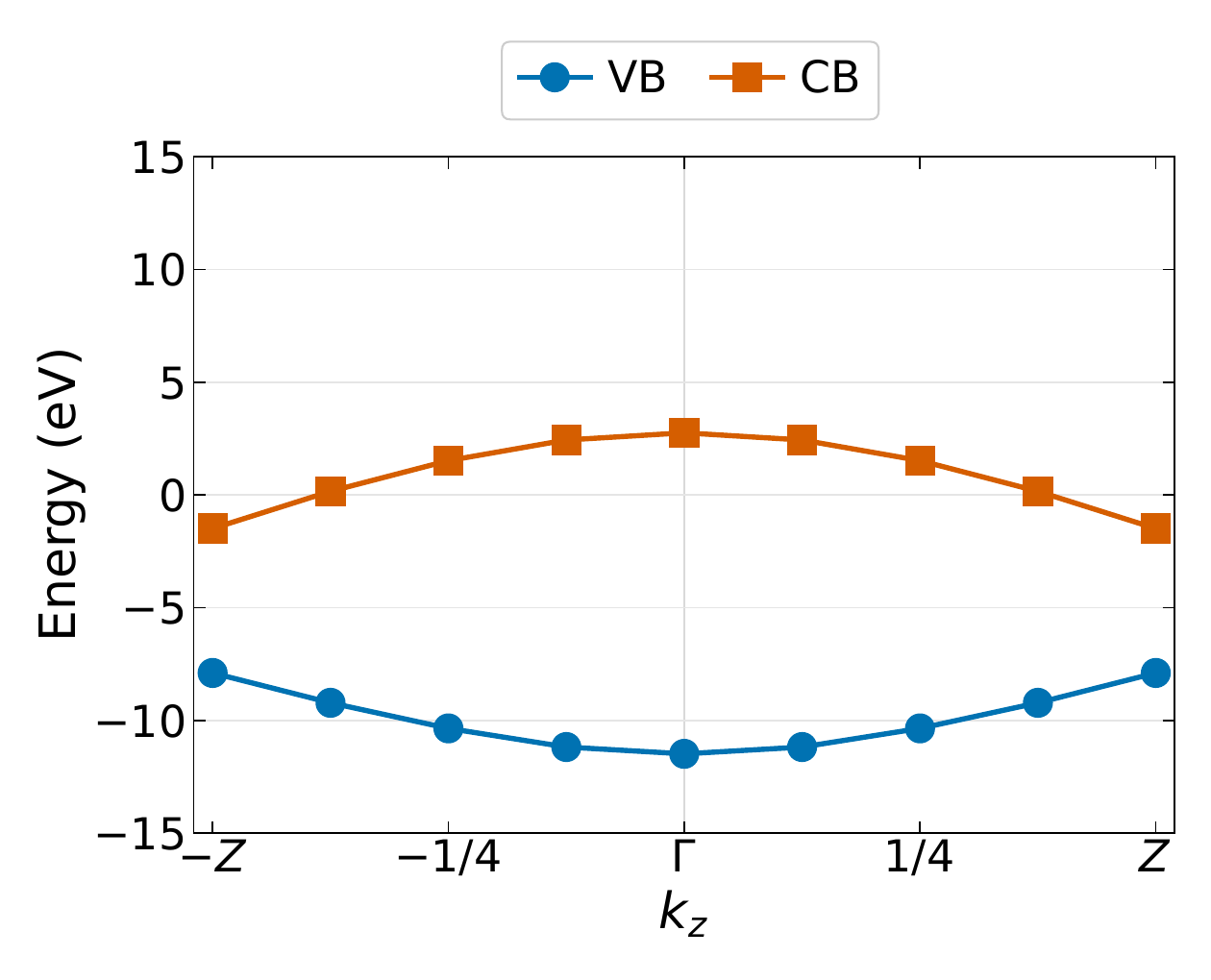}
    \par (b)
  \end{minipage}
  \caption{Band structure of the stretched hydrogen chain with an H--H
    separation of $1.5$~\AA, computed using (a) HSE06 and (b) $k$-CAS
    with the cc-pVTZ basis and a $1\times1\times8$ $k$-point mesh.
    Blue circles and orange squares denote the valence (VB) and conduction (CB)
    bands, respectively.
    HSE06 bands are obtained from orbital energies, while $k$-CAS bands
    are obtained from total-energy differences using the lowest
    electron-removal and electron-addition roots in each momentum sector.}
  \label{fig:hchain_tz_bands}
\end{figure*}

In Table~\ref{tab:hchain_methods}, we compare the band edges and band gaps computed using different methods. 
On the sampled mesh, $k$-CAS and HF predict insulating behavior, with
band gaps of $6.41$ and $3.16$~eV, respectively, while HSE06 predicts
a narrow gap of $0.28$~eV. PBE predicts metallic behavior, with a signed
band-edge separation of $-0.08$~eV indicating band overlap. The $k$-CAS treatment includes all occupied orbitals in the active space
and treats electron correlation exactly within this space, capturing
the multiconfigurational character associated with the stretched H--H
separation. 
Relative to $k$-CAS, the smaller gaps predicted by
the single-determinant methods arise from both
higher valence-band maxima and lower conduction-band
minima, with the larger differences occurring at the
conduction-band edge. The nearly vanishing PBE gap
is consistent with the tendency of semilocal
functionals to favor electron delocalization in
strongly correlated systems.\cite{Cohen2008} Incorporating screened
exact exchange in HSE06 increases the gap only
slightly for this system.\cite{Heyd2003HSE,Krukau2006HSE}

Figure~\ref{fig:hchain_tz_bands} compares the HSE06 and $k$-CAS band
structures. Both methods predict a direct gap at
the zone boundary on the sampled mesh. However,
the $k$-CAS bands exhibit a smaller dispersion,
particularly for the conduction band, indicating
that the multiconfigurational treatment affects
not only the band gap but also the momentum
dependence of the electron-addition and
electron-removal energies. The PBE and HF band
structures are provided in Fig.~S1 of the
Supporting Information. Additional valence and
conduction bands are compared in Fig.~S2.
The closely spaced $k$-CAS bands correspond to
distinct many-electron charged states, whereas
the higher HSE06 conduction bands are separated
more substantially from the lowest conduction band.

\begin{table}[tb]
  \centering
  \caption{$k$-mesh dependence of the hydrogen-chain $k$-CAS band edges
    and gap in cc-pVTZ. The $n_k=16$ values were obtained with DMRG as
    the active-space solver for CAS(32e,32o).
    All energies are in eV.}
  \label{tab:hchain_kmesh}
  \begin{tabular*}{\columnwidth}{@{\extracolsep{\fill}}crrr@{}}
    \hline\hline
    $n_k$ & VBM & CBM & $E_g$ \\
    \hline
    1 & $-20.17$ & $10.87$ & $31.05$ \\
    3 & $-10.15$ & $2.15$ & $12.30$ \\
    5 & $-8.52$ & $-0.12$ & $8.40$ \\
    7 & $-8.04$ & $-1.01$ & $7.04$ \\
    8 & $-7.90$ & $-1.49$ & $6.41$ \\
    16 & $-7.82$ & $-1.44$ & $6.37$ \\
    \hline\hline
  \end{tabular*}
\end{table}

We next investigate the dependence of the $k$-CAS band edges and band
gap on the number of sampled $k$-points (Table~\ref{tab:hchain_kmesh}).
The gap decreases substantially
with increasing mesh size, from $31.05$~eV at
$n_k=1$ to $7.04$~eV at $n_k=7$ and
$6.41$~eV at $n_k=8$.
To obtain a reference value on a denser mesh,
we performed DMRG calculations at $n_k=16$,
for which the CAS(32e,32o) active space is too
large for exact diagonalization.
We extrapolated the energies of the
$N-1$, $N$, and $N+1$ states to zero discarded
weight, giving a gap of $6.37$~eV. The
extrapolations are shown in Fig.~S3 of the
Supporting Information.
The extrapolated $n_k=16$ gap of $6.37$~eV is
close to the $n_k=8$ value of $6.41$~eV, with
both band edges shifted upward by less than
$0.1$~eV.
In addition, the
even and odd meshes differ in their sampling
of the Brillouin-zone boundary, which contributes
to the observed variation in the band edges.
The close agreement between the $n_k=8$ and
$n_k=16$ gaps suggests that the even-mesh results
are approaching convergence with respect to the
$k$-point mesh. 

\begin{table}[tb]
  \centering
  \caption{Basis-set dependence of the hydrogen-chain $k$-CAS band
    edges and gap on a $1\times1\times8$ $k$-point mesh, in eV.}
  \label{tab:hchain_basis}
  \begin{tabular*}{\columnwidth}{@{\extracolsep{\fill}}lrrr@{}}
    \hline\hline
    Basis & VBM & CBM & $E_g$ \\
    \hline
    cc-pVDZ & $-7.88$ & $-1.44$ & $6.44$ \\
    cc-pVTZ & $-7.90$ & $-1.49$ & $6.41$ \\
    cc-pVQZ & $-7.89$ & $-1.52$ & $6.37$ \\
    \hline\hline
  \end{tabular*}
\end{table}

In contrast, the dependence on the one-electron
basis set is relatively small (Table~\ref{tab:hchain_basis}).
On the $1\times1\times8$ mesh, the gap decreases
from $6.44$~eV with cc-pVDZ to $6.41$~eV
with cc-pVTZ and $6.37$~eV with cc-pVQZ.
The total variation is only $0.07$~eV,
considerably smaller than the changes associated
with the $k$-point mesh. This indicates that,
within the present active-space model, the
one-electron basis is reasonably converged,
whereas finite-size effects remain significant.

These results demonstrate that $k$-CASSCF
provides a qualitatively different description
of the electronic structure of the stretched
hydrogen chain compared with the single-determinant
methods considered here. They also emphasize
the importance of systematic $k$-point convergence
when calculating band gaps from correlated
many-electron states.


\subsubsection{Tetraaquaoxonickel(II) (\ce{[NiO(H2O)4]}) chain}
\label{sec:results_nioaqua}

\begin{figure}[htbp]
  \centering
  \includegraphics[width=0.65\linewidth]{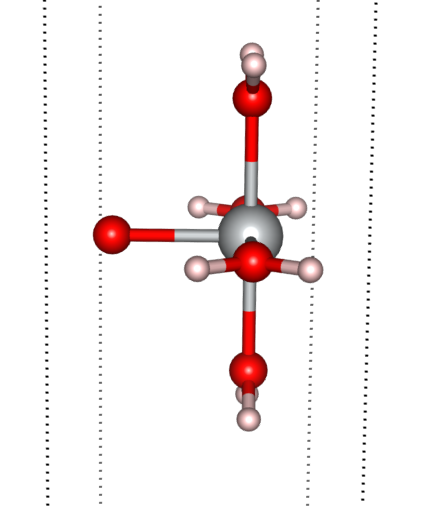}
  \caption{Unit cell of the one-dimensional
    \ce{[NiO(H2O)4]} chain. Ni, O, and H atoms are shown in gray, red,
    and pale pink, respectively.}
  \label{fig:nioaqua_structure}
\end{figure}

Beyond the hydrogen chain, we next consider
a transition-metal system in which local electron correlation and
metal--ligand charge transfer can both influence the electronic structure.
Bulk \ce{NiO} provides a familiar example of this interplay, with its
insulating behavior reflecting strong local Coulomb interactions and
charge-transfer effects.\cite{Sawatzky1984NiO}
Motivated by this physics, we study the one-dimensional \ce{[NiO(H2O)4]}
chain, whose repeating Ni--O units and aqua coordination provide a
tractable setting for investigating how a multiconfiguration treatment of
the metal-centered states influences the band structure and insulating gap.

As shown in Figure~\ref{fig:nioaqua_structure}, the unit cell contains one
\ce{[NiO(H2O)4]} formula unit, with a lattice parameter of 4.18~\AA\ along
$x$ and a Ni--O bond distance of 2.09~\AA.
The transverse cell
dimensions were set to 20~\AA{} to minimize
interactions between periodic images.

We employed the GTH-SZV-MOLOPT-SR basis for Ni and GTH-SZV for O and H,
together with the corresponding GTH-PADE pseudopotentials. 
The initial active orbitals
were selected using $k$-AVAS applied to
the Hartree--Fock orbitals, targeting the
Ni $3d_{z^2}$ and $3d_{x^2-y^2}$ orbitals.
The active space contained two electrons in
two orbitals per unit cell, corresponding to
CAS(16e,16o) on the $8\times1\times1$ mesh.
The neutral ground state was treated as a
singlet ($S=0$), while the electron-removal
and electron-addition states were doublets
($S=1/2$). Correlation beyond the active
space was included using $k$-MC-PDFT with
the tPBE on-top functional ($k$-tPBE).

\begin{figure*}[htbp]
  \centering
  \begin{minipage}[c]{0.48\textwidth}
    \centering
    \includegraphics[width=\linewidth]{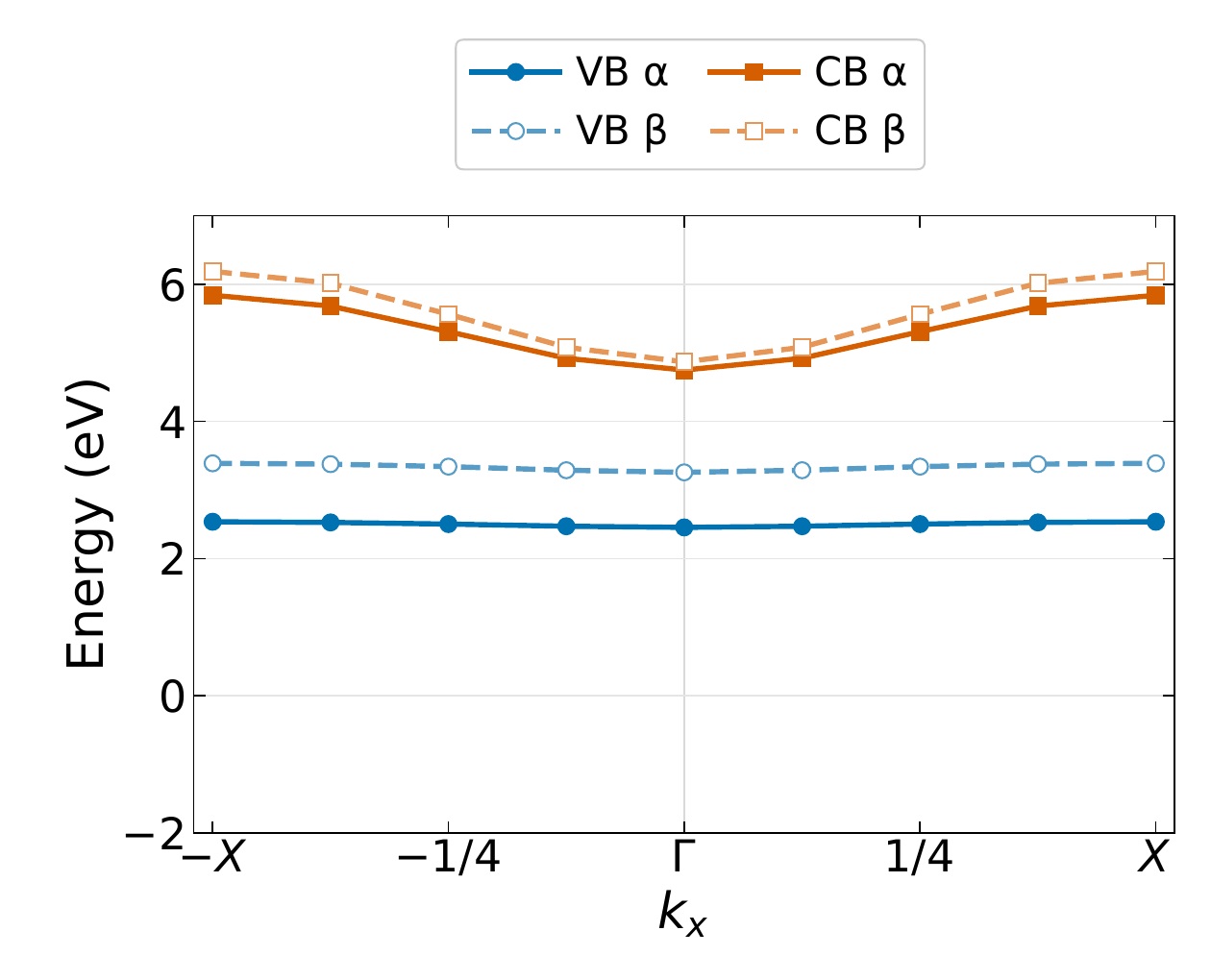}
    \par\smallskip (a)
  \end{minipage}\hfill
  \begin{minipage}[c]{0.48\textwidth}
    \centering
    \includegraphics[width=\linewidth]{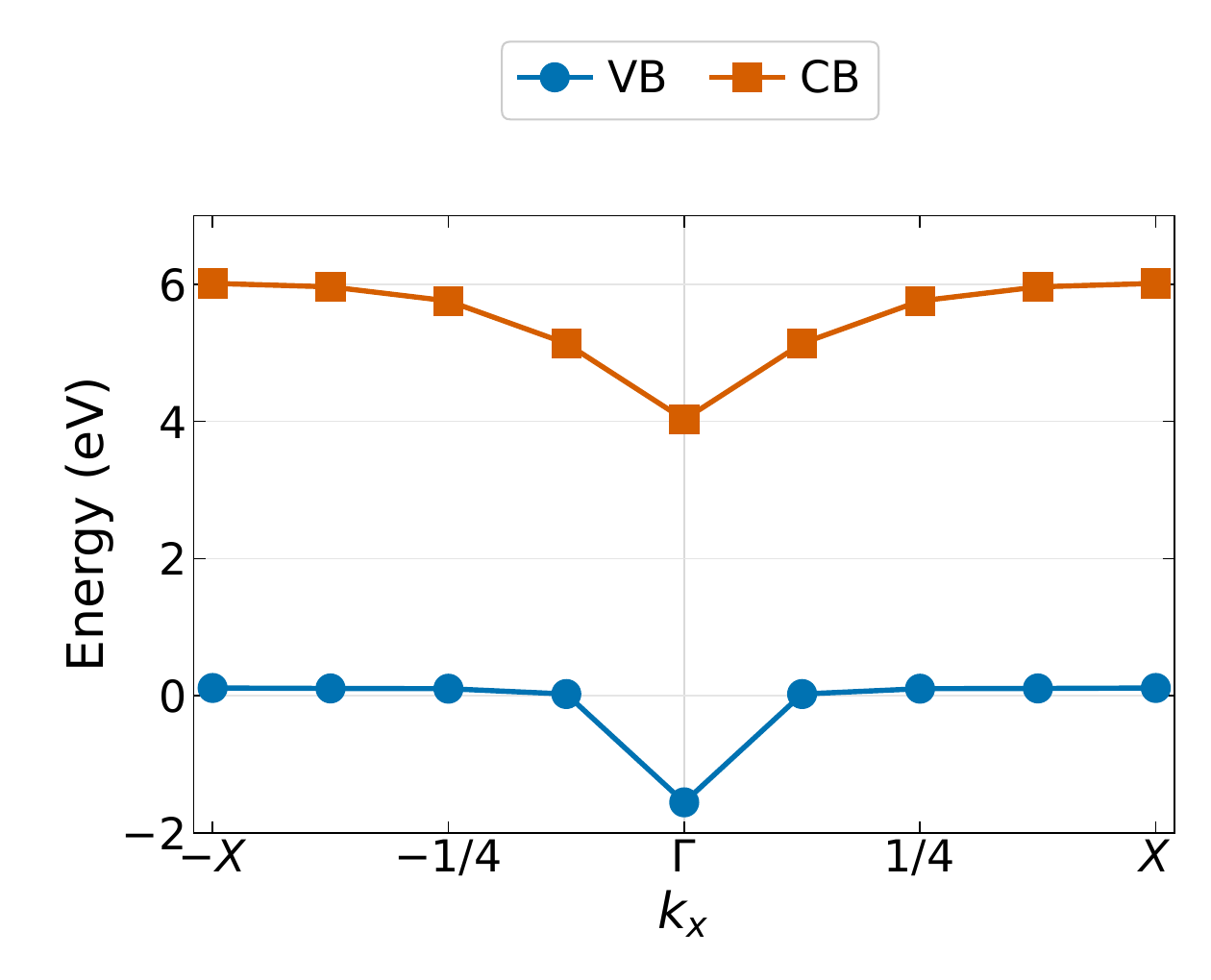}
    \par\smallskip (b)
  \end{minipage}
  \caption{Band structures of the \ce{[NiO(H2O)4]} chain on an
    $8\times1\times1$ $k$-point mesh: (a) HSE06 and (b) $k$-tPBE. Blue circles and orange squares denote the VB and CB,
    respectively. In (a), solid curves with filled markers denote
    $\alpha$ spin and dashed curves with open markers denote $\beta$ spin.}
  \label{fig:niaqua_bands}
\end{figure*}

\begin{table}[tb]
  \centering
  \caption{Band edges and gaps of \ce{[NiO(H2O)4]} on the
    $8\times1\times1$ mesh, in eV. Mean-field band edges are extrema over
    both spin channels, identified by superscripts $\alpha$ and $\beta$.
    $k$-CAS and $k$-tPBE use neutral and charged-state
    total-energy differences.}
  \label{tab:niaqua_methods}
  \begin{tabular*}{\columnwidth}{@{\extracolsep{\fill}}lrrr@{}}
    \hline\hline
    Method & VBM & CBM & $E_g$ \\
    \hline
    HSE06 & $3.39^{\beta}$ & $4.75^{\alpha}$ & $1.36$ \\
    PBE & $3.03^{\alpha}$ & $2.67^{\alpha}$ & $-0.36$ \\
    UHF & $0.75^{\beta}$ & $10.45^{\beta}$ & $9.70$ \\
    $k$-CAS & $-2.65$ & $5.73$ & $8.38$ \\
    $k$-tPBE & $0.11$ & $4.03$ & $3.91$ \\
    Exp.\textsuperscript{a} & & & $4.3$ \\
    \hline\hline
  \end{tabular*}
  \par\smallskip
  \begin{minipage}{\columnwidth}
    \footnotesize\raggedright
    \textsuperscript{a}Experimental photoemission gap of bulk \ce{NiO}.\cite{Sawatzky1984NiO}
  \end{minipage}
\end{table}

In Table~\ref{tab:niaqua_methods}, we report the computed VBM, CBM,
and band gaps obtained
with different electronic structure methods. The PBE, HSE06, and UHF band
edges are obtained from spin-resolved orbital energies, whereas the
$k$-CAS and $k$-tPBE gaps are calculated from neutral and
charged-state total-energy differences. 
PBE predicts overlapping valence and conduction
bands, with a negative gap of $-0.36$~eV.
HSE06 opens a gap of 1.36~eV, whereas UHF
predicts a much larger gap of 9.70~eV.
The $k$-CAS gap is 8.38~eV and decreases
to 3.91~eV with $k$-tPBE.

The $k$-tPBE gap is close to the
experimental photoemission gap of 4.3~eV
reported for bulk \ce{NiO}.\cite{Sawatzky1984NiO} However, this agreement should be interpreted
with caution because the present one-dimensional,
water-coordinated chain differs substantially
from the three-dimensional crystal. In addition,
the active space includes only two Ni-centered
orbitals per unit cell and does not explicitly
describe the full set of metal--ligand
charge-transfer configurations relevant to
bulk \ce{NiO}. The comparison therefore provides
a useful reference rather than a quantitative
validation of the calculated gap.


Figure~\ref{fig:niaqua_bands} compares the HSE06 and $k$-tPBE
band structures. 
Both methods predict an indirect gap, with the CB
minimum at $\Gamma$ and the VB maximum at the zone boundary. HSE06 gives nearly flat VBs and more dispersive
CBs, with a smooth conduction minimum at $\Gamma$. The $k$-tPBE VB is also relatively flat away from
$\Gamma$, but both VB and CB exhibit pronounced minima at this point. The $k$-tPBE CB is also more dispersive than its HSE06 counterpart. The corresponding PBE, UHF,
and $k$-CAS band structures are provided
in Figs.~S4 and S5 of the Supporting
Information.

To better understand the correlated band
structure, particularly the pronounced
valence-band minimum at $\Gamma$, we analyzed the
electron-removal and electron-addition transition
weights from the neutral singlet to the three
lowest $k$-CAS doublet states in each momentum
sector. These weights measure the single-electron
character of the charged states. Theoretical
details of computing these weights, together with
the resulting weights across the $k$-mesh
(Fig.~S6), are given in the Supporting Information.
At $\Gamma$, the lowest removal state carries only
about 0.10\% of the total removal weight, compared
with 67--69\% at the other sampled momenta. Thus,
although this state produces a pronounced minimum
in the calculated valence band, it has very little
single-electron removal character. In contrast,
the lowest addition state carries approximately
67\% of the addition weight at $\Gamma$, decreasing
to approximately 23\% at $X$.
The lowest-energy charged states therefore do not
necessarily correspond to the dominant features
in the electron-removal or electron-addition
spectra, and their energies and transition weights
must be considered together when interpreting
correlated band structures.

Next, we examine the dependence of the correlated band gaps on the
$k$-point mesh (Table~\ref{tab:niaqua_kmesh}). The $k$-CAS
gap decreases from 22.34~eV at $n_k=1$ to 8.43~eV at $n_k=3$, followed by
smaller, nonmonotonic variations between 8.17 and 8.38~eV for $n_k=5$--8.
In contrast, the $k$-tPBE gap decreases monotonically from 22.04 to 3.91~eV over the same sequence of meshes.
Between $n_k=7$ and $n_k=8$, the gaps change by 0.10~eV for $k$-CAS and
$-0.24$~eV for $k$-tPBE. Although these changes are smaller than those observed for the coarser meshes, additional calculations would be required to establish convergence.

Overall, the \ce{[NiO(H2O)4]} chain demonstrates the ability of $k$-MCSCF
and $k$-MC-PDFT to describe correlated electron-addition and
electron-removal states in a periodic transition-metal system.
The transition-weight analysis further shows why charged-state energies alone are insufficient to characterize the corresponding spectral features.

\begin{table*}[tb]
  \centering
  \caption{$k$-mesh dependence of the \ce{[NiO(H2O)4]} band edges and
    gaps computed with $k$-CAS and $k$-tPBE on
    $n_k\times1\times1$ meshes, in eV.}
  \label{tab:niaqua_kmesh}
  \begin{tabular*}{\textwidth}{@{\extracolsep{\fill}}crrrrrr@{}}
    \hline\hline
    & \multicolumn{3}{c}{$k$-CAS} & \multicolumn{3}{c}{$k$-tPBE} \\
    \cline{2-4}\cline{5-7}
    $n_k$ & VBM & CBM & $E_g$ & VBM & CBM & $E_g$ \\
    \hline
    1 & $-17.06$ & $5.28$ & $22.34$ & $-17.40$ & $4.64$ & $22.04$ \\
    3 & $-1.89$ & $6.54$ & $8.43$ & $-0.96$ & $5.28$ & $6.23$ \\
    5 & $-2.15$ & $6.03$ & $8.17$ & $-0.30$ & $4.54$ & $4.84$ \\
    7 & $-2.48$ & $5.79$ & $8.28$ & $0.01$ & $4.16$ & $4.15$ \\
    8 & $-2.65$ & $5.73$ & $8.38$ & $0.11$ & $4.03$ & $3.91$ \\
    \hline\hline
  \end{tabular*}
\end{table*}


\subsubsection{Calcium cuprate (\ce{[CaCuO2]}) sheet}
\label{sec:results_cacuo2}
\begin{figure}[htbp]
  \centering
  \begin{minipage}[c]{0.48\linewidth}
    \centering
    \includegraphics[width=\linewidth]{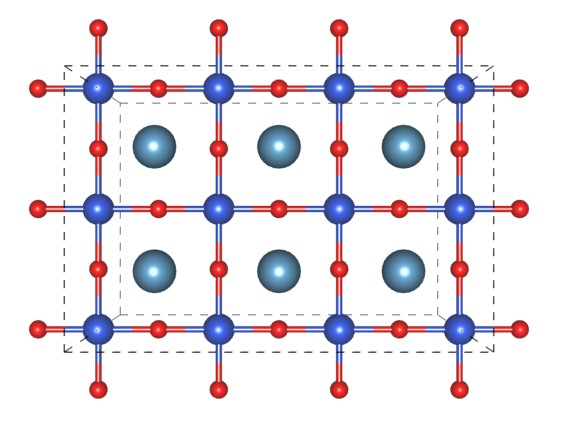}
    \par\smallskip (a)
  \end{minipage}\hfill
  \begin{minipage}[c]{0.48\linewidth}
    \centering
    \includegraphics[width=\linewidth]{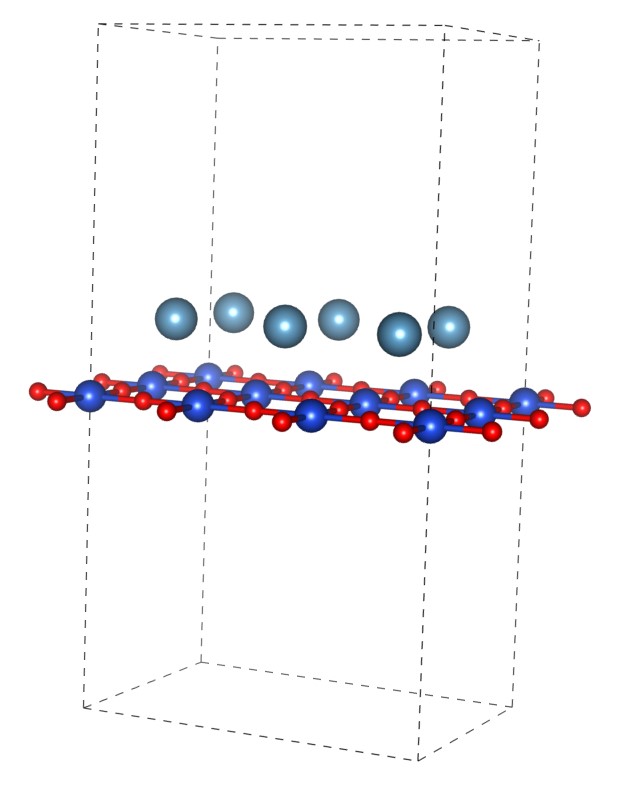}
    \par\smallskip (b)
  \end{minipage}
  \caption{Supercell structure of the \ce{[CaCuO2]} sheet:
    (a) Top view and (b) oblique view of the simulated sheet. Color scheme: Ca, Cu, and O atoms are shown in teal, blue, and red, respectively.
    Dashed lines indicate cell boundaries.}
  \label{fig:cacuO2_structure}
\end{figure}

We next consider a two-dimensional \ce{[CaCuO2]} sheet
as a simplified model of the three-dimensional
bulk cuprate. The \ce{CuO2} plane allows us
to examine the interplay of local electron correlation and
metal--ligand charge transfer relevant to high-temperature
superconductivity.~\cite{Dagotto1994Cuprates}
These effects can be studied using Emery's three-band model, which
includes Cu $3d_{x^2-y^2}$ and two O $2p$
orbitals.~\cite{Emery1987ThreeBand}

\begin{figure*}[htbp]
  \centering
  \begin{minipage}[c]{0.48\textwidth}
    \centering
    \includegraphics[width=\linewidth]{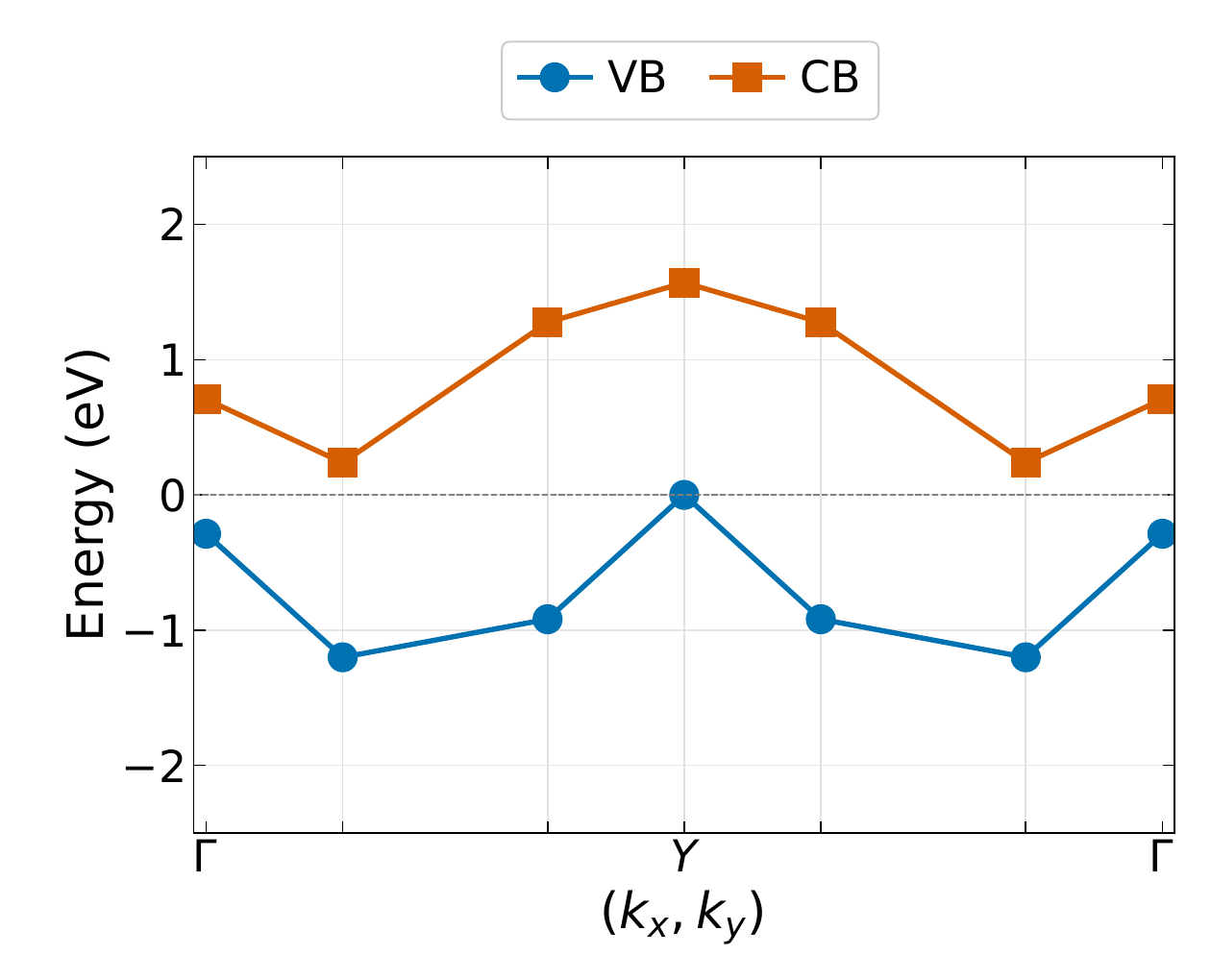}
    \par\smallskip (a)
  \end{minipage}\hfill
  \begin{minipage}[c]{0.48\textwidth}
    \centering
    \includegraphics[width=\linewidth]{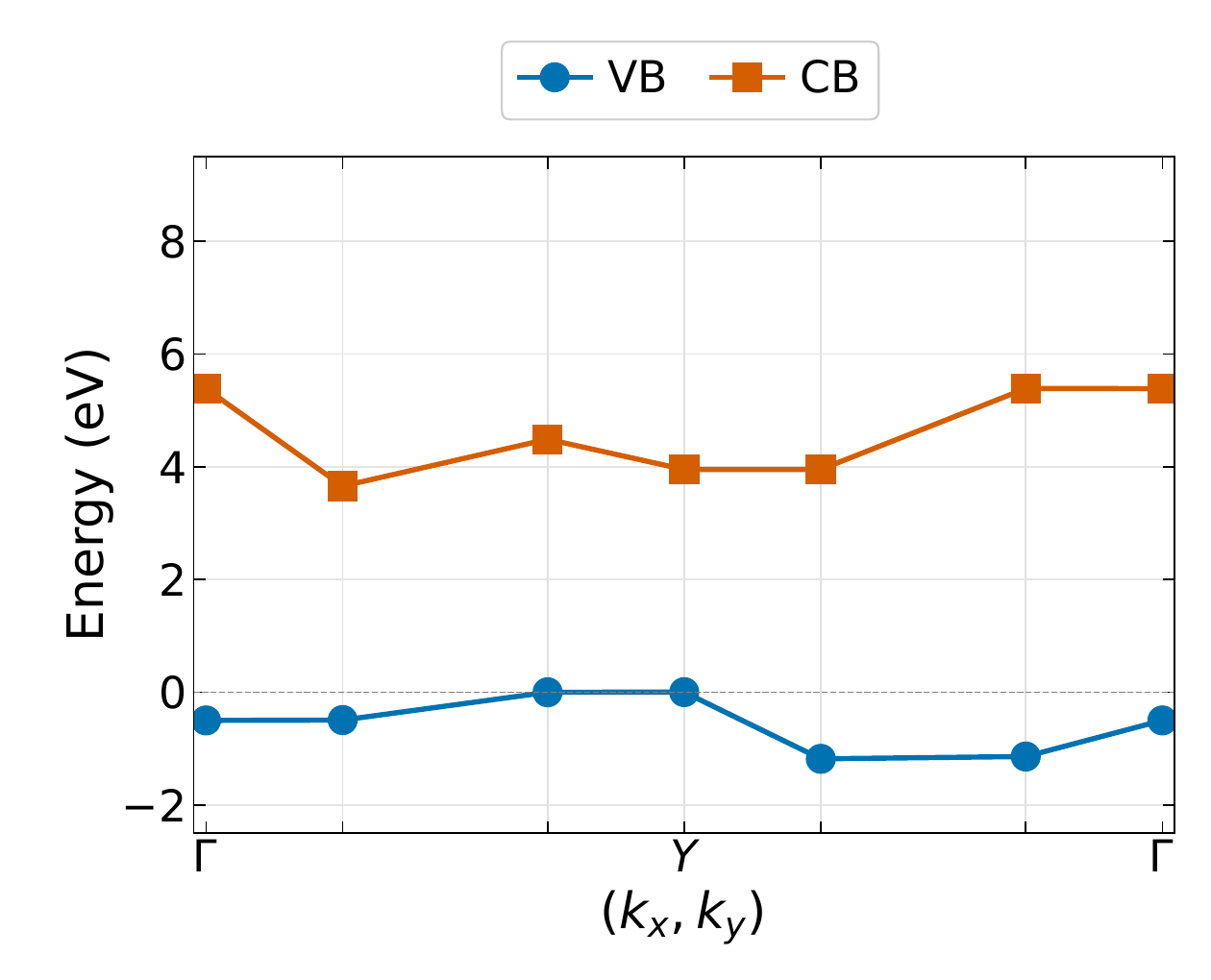}
    \par\smallskip (b)
  \end{minipage}
  \caption{Band structures of the \ce{[CaCuO2]} sheet on the
    $3\times2\times1$ mesh: (a) HSE06 and (b) $k$-tPBE.
    Energies are referenced to the valence-band maximum; note the
    different energy scales of the two panels. Blue circles and orange
    squares denote the VB and CB, respectively.
    The corresponding $k$-CAS bands are given in Fig.~S7 of the Supporting Information.}
  \label{fig:cuo2_bands}
\end{figure*}

The model structure is shown in Figure~\ref{fig:cacuO2_structure}. Each
square unit cell contains one Ca, one Cu, and two O
atoms, with in-plane lattice parameters
$a=b=3.87$~\AA. The Cu and O atoms lie in the
same plane, while Ca is positioned 1.59~\AA{}
above it. Periodicity is restricted to two
dimensions, with 20~\AA{} of vacuum separating
periodic slab images. We employ
GTH-SZV-MOLOPT-SR basis sets for Ca and Cu,
GTH-SZV-MOLOPT for O, and GTH-PADE
pseudopotentials.

The active space contains five electrons in three orbitals per unit cell, corresponding to the Cu
$3d_{x^2-y^2}$ orbital and the two bond-directed O $2p_\sigma$ orbitals ($2p_x$ and $2p_y$).
On the $3\times2\times1$ mesh, this gives CAS(30e,18o). This choice includes the orbitals
associated with Cu--O charge transfer and allows
their electron correlation to be treated explicitly
within the active space.

For each mesh and method, the lowest-energy computed neutral singlet is used as the reference
state. On the $3\times2\times1$ mesh, this state
has total momentum $\Gamma$ for $k$-CAS and $(-1/3,-1/2,0)$ for
$k$-tPBE. The momenta of the electron-addition and electron-removal states are defined relative
to the corresponding neutral reference.
Because the tPBE energies are evaluated on fixed $k$-CAS wave functions, the on-top functional
recovers different amounts of correlation energy in different momentum sectors and can therefore
change the energetic order of the neutral singlets. Further confirmation of this ordering would
require a periodic NEVPT2 implementation based on the $k$-CAS wave functions, which is beyond
the scope of this work.

Table~\ref{tab:cacuO2_edges} reports the calculated gaps for the $2\times2\times1$ and $3\times2\times1$ meshes.
The $k$-CAS gap increases from 5.88 to 7.33~eV, whereas the $k$-tPBE gap increases from 3.14 to 3.66~eV.
Thus, the inclusion of correlation beyond the active space through the tPBE functional
reduces the gap substantially on both meshes.
On the $3\times2\times1$ mesh, the reduction
is 3.67~eV, illustrating the importance
of correlation contributions not included
in the $k$-CAS reference.

Figure~\ref{fig:cuo2_bands}(b) shows the $k$-tPBE electron-removal and electron-addition
bands on the $3\times2\times1$ mesh. The valence-band maximum occurs at Y, while the conduction-band minimum is located at $(1/3,0)$, giving an indirect gap of 3.66~eV on the sampled mesh. The difference between the gaps obtained with the two meshes indicates that convergence with respect to $k$-point sampling has not yet been established.
HSE06 (Fig.~\ref{fig:cuo2_bands}(a)) also places the valence-band maximum at Y and the conduction-band minimum at $(1/3,0)$, but predicts a much smaller indirect gap of 0.24~eV on the sampled mesh. Note that the HSE06 bands are obtained from orbital energies, whereas the $k$-tPBE bands are obtained from electron-removal and electron-addition energies.

An optical gap of approximately 1.8~eV has been reported for single-crystalline
infinite-layer \ce{CaCuO2} films.\cite{Kan2004CaCuO2Optical,Wagner2014Cuprates}
The calculated $k$-tPBE gap of 3.66~eV is larger than this experimental
value. However, the comparison is not direct: the present model represents an
isolated two-dimensional sheet rather than the three-dimensional infinite-layer
crystal. Furthermore, the calculated fundamental gap is obtained from
electron-addition and electron-removal energies, whereas the experimental
optical gap includes electron--hole interactions. The finite $k$-point mesh
and the restricted active space introduce additional uncertainties.

These calculations demonstrate the applicability of $k$-MCSCF and $k$-MC-PDFT to a two-dimensional
transition-metal oxide with a multiorbital active space. They also
show the substantial effect of the correlation correction on the calculated gap. A quantitative
description of the electronic structure of bulk \ce{CaCuO2} will require further convergence
studies and a more complete treatment of the crystal environment.

\begin{table}[htbp]
  \centering
  \caption{Sampled fundamental gaps (eV) of the \ce{[CaCuO2]} sheet
    computed with $k$-CAS and $k$-tPBE.}
  \label{tab:cacuO2_edges}
  \begin{tabular*}{\columnwidth}{@{\extracolsep{\fill}}llr@{}}
    \hline
    Mesh & Method & Gap \\
    \hline
    $2\times2\times1$ & $k$-CAS & 5.88 \\
    $2\times2\times1$ & $k$-tPBE & 3.14 \\
    $3\times2\times1$ & $k$-CAS & 7.33 \\
    $3\times2\times1$ & $k$-tPBE & 3.66 \\
    \hline
  \end{tabular*}
\end{table}

\subsubsection{Band structure of BCC hydrogen}
\label{sec:results_hcube}

\begin{figure}[htbp]
  \centering
  \includegraphics[width=\linewidth]{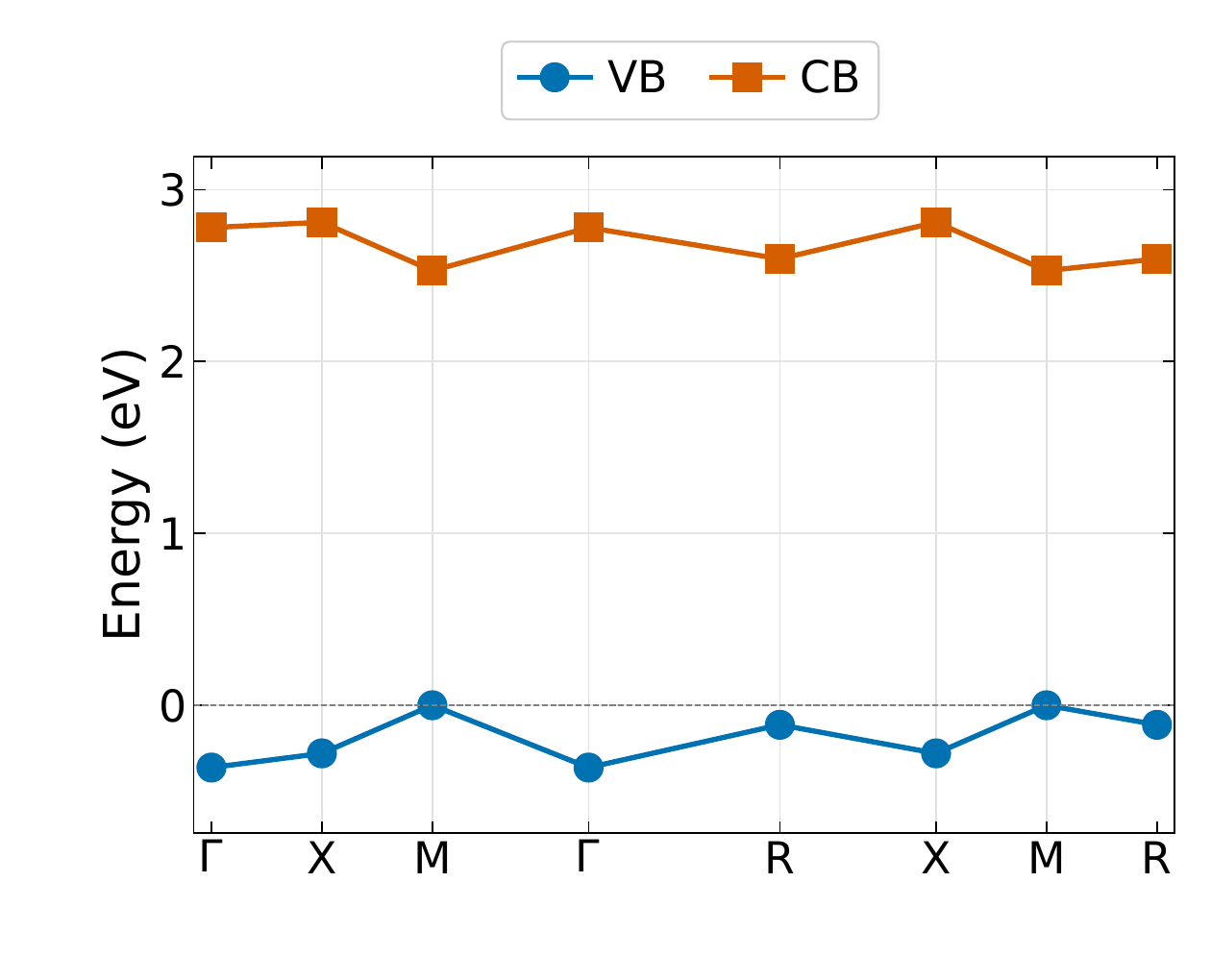}
  \caption{Valence and conduction bands of BCC hydrogen computed with
    $k$-CASCI using the cc-pVDZ basis set on a $2\times2\times2$ $k$-point mesh.
    The plot connects sampled high-symmetry points.
    Energies are referenced to the valence-band maximum.}
  \label{fig:hcube_bands}
\end{figure}

We next consider atomic hydrogen on a body-centered cubic (BCC) lattice as a three-dimensional test of the periodic multiconfiguration method. At sufficiently large interatomic separations, reduced orbital overlap increases the importance of electron correlation and near-degenerate electronic configurations. This simple system provides a useful model for examining the competition between electron localization and delocalization in three dimensions.

\begin{table}[tb]
  \centering
  \caption{Band gap of BCC hydrogen computed with $k$-CAS, compared with literature values.}
  \label{tab:hcube_gap_comparison}
  \begin{tabular*}{\columnwidth}{@{\extracolsep{\fill}}lcc@{}}
    \hline
    Method & $E_g$ (eV) & Reference \\
    \hline
    PZ81 (LSDA) & 0 & \citenum{Pfrommer1998BCCHydrogen} \\
    PW91 (GGA) & 0.7 & \citenum{Pfrommer1998BCCHydrogen} \\
    VQMC & 2.2 & \citenum{Li2002BCCHydrogen} \\
    PBE (GGA)+$GW$ & 2.5--2.7 & \citenum{Li2002BCCHydrogen} \\
    $k$-CAS & 2.53 & This work \\
    \hline
  \end{tabular*}
\end{table}

We use a cubic BCC cell with lattice parameter \(a=2.79\) \AA{} and hydrogen atoms at \((0,0,0)\) and \((a/2,a/2,a/2)\). Calculations were performed using the all-electron cc-pVDZ basis set, Gaussian density fitting, and a \(2\times2\times2\) $\mathbf k$-point mesh. $k$-AVAS was used to select the H \(1s\)-derived active orbitals, with two electrons in two orbitals per computational cell, corresponding to CAS(16e,16o) on the sampled mesh. The electron-removal and electron-addition energies were obtained from total-energy differences between the neutral singlet at \(\Gamma\) and the lowest computed charged doublet in each momentum sector.

Figure~\ref{fig:hcube_bands} shows the resulting $k$-CAS band structure along the high-symmetry path \(\Gamma\)--X--M--\(\Gamma\)--R--X--M--R. The valence-band maximum and conduction-band minimum both occur at M, giving a direct gap of 2.53~eV on the sampled mesh. The frontier bands exhibit relatively small dispersion.

Table~\ref{tab:hcube_gap_comparison} compares the calculated gap with previously reported results. Semilocal density functionals predict substantially smaller gaps: PZ81 (LSDA) gives a metallic state, while PW91 (GGA) yields a gap of 0.7~eV. The $k$-CAS gap of 2.53~eV is close to the reported variational quantum Monte Carlo (VQMC) value of 2.2~eV and lies within the PBE+$GW$ range of 2.5--2.7~eV. This agreement is encouraging, and confirming convergence with respect to $k$-point sampling would further establish the quantitative accuracy of the present calculation.

Assessing $k$-mesh convergence requires larger meshes.
For the hydrogen cube, $3\times3\times3$ and $4\times4\times4$ meshes
require CAS(54e,54o) and CAS(128e,128o), respectively,
even with only two active orbitals per cell. Their neutral $M_S=0$
spaces contain approximately $3.8\times10^{30}$ and $5.7\times10^{74}$
determinants before momentum reduction, making full CI impractical.
Thus, much denser $k$-meshes require a more scalable, approximate
active-space solver. Partitioning the active space into smaller
fragments and treating interfragment correlation through LAS state
interaction (LASSI) offers a promising route toward this
goal.\cite{Hermes2019,King2025}


\subsection{Intralayer and interlayer magnetic correlations in \ce{CrI2}}
\label{sec:results_cri2}

\begin{figure}[htbp]
  \centering
  \includegraphics[width=0.7\linewidth]{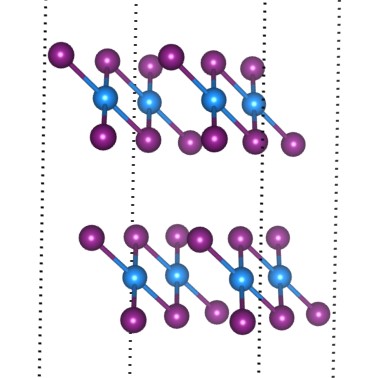}
  \caption{Layered \ce{CrI2} model with Cr and I atoms shown in blue
    and purple, respectively.}
  \label{fig:cri2_structure}
\end{figure}

Multiconfiguration methods play an important role in describing magnetic
exchange interactions, as demonstrated across a wide range of molecular
systems.\cite{Sharma2014FeS,Hermes2025LASSIS} By treating ionic and covalent
configurations on an equal footing, they account for electron correlation
within the chosen active space and provide direct access to spin--spin
correlation functions, enabling a description of magnetic correlations
beyond model spin Hamiltonians. Following the band-structure applications,
we use periodic MCSCF with DMRG as the active-space solver to
investigate intralayer and interlayer magnetic interactions in chromium
diiodide (\ce{CrI2}).\cite{Zhang2020CrI2} It is a layered van der Waals
magnet with nominally high-spin $d^4$ Cr(II) centers. Experimental studies
based on neutron diffraction have suggested a helimagnetic ground state in
bulk \ce{CrI2}, with a helical arrangement of the Cr
moments.\cite{Schneeloch2024CrI2} In this study, we examine correlations
between Cr atoms within the same layer and across the two layers of the
bilayer model shown in Figure~\ref{fig:cri2_structure}.

The model consists of a six-atom bilayer cell containing two Cr and four I atoms, with one Cr atom in each layer. The separation between the Cr planes is 6.74~\AA, corresponding to the experimental bulk layer spacing.\cite{Yu2026CrI2}
The experimental in-plane lattice parameters and atomic coordinates were retained, and 20~\AA{} of vacuum was introduced between periodic images of the bilayer. Calculations
were performed using GTH-DZVP-MOLOPT-SR basis sets, GTH-PADE pseudopotentials, Gaussian density fitting, and a $2\times2\times1$ $k$-point mesh. The active space comprises the Cr $3d$ orbitals, giving CAS(8e,10o) per bilayer
cell and CAS(32e,40o) on the $2\times2\times1$ mesh. Starting from orbitals selected using $k$-AVAS, we optimized the orbitals for the maximum-spin state using $k$-MCSCF
with DMRG as the active-space solver. The optimized orbitals were then used to calculate the singlet ($S=0$) state with DMRG, employing a bond dimension of 1024.
The discarded weights were well below $10^{-7}$ for the maximum-spin state
and of order $10^{-5}$ for the singlet.

We evaluated real-space spin--spin correlations from the one- and two-body reduced density matrices
of the DMRG wave functions. For Cr
sites $i$ and $j$, the correlation
function is defined as
$C_{ij}=\mathrm{Re}\langle
\hat{\mathbf S}_i\cdot\hat{\mathbf S}_j
\rangle$, where the local spin
operators are constructed from a
L\"owdin partition of the active-space
orbitals (see Spin--spin correlations from reduced density matrices in the
Supporting Information). Positive
and negative values indicate
ferromagnetic and antiferromagnetic
correlations, respectively.

To distinguish correlations within
and between layers, we define the
displacement-resolved quantity

\begin{equation}
\begin{aligned}
 \overline{C}_{\ell\ell'}(n_1,n_2) &=\frac{1}{N_{\mathrm{cell}}}
 \sum_{\mathbf R}\left\langle\hat{\mathbf S}_{\mathbf R\ell}\cdot
 \hat{\mathbf S}_{\mathbf R+\Delta,\ell'}\right\rangle \\
 \Delta &=n_1\mathbf a_1+n_2\mathbf a_2,
\end{aligned}
 \label{eq:cri2_displacement_correlation}
\end{equation}

where $\ell$ and $\ell'$ label the layers, $\mathbf a_1$ and $\mathbf a_2$
are primitive in-plane lattice vectors, and the sum averages over the four
cells of the $2\times2$ supercell. Thus, $\Delta=(0,0)$ denotes the
intra-cell interlayer pair, whereas the remaining displacements denote
inter-cell pairs. For intralayer entries, the two layers are additionally
averaged.

\begin{table}[htbp]
  \centering
  \caption{Intralayer and interlayer spin--spin correlations $C_{ij}$ between Cr
    atoms in the $2\times2\times1$ \ce{CrI2} bilayer supercell for the
    singlet ($S=0$) and highest-spin ($S=16$) states. All values are reported
    in atomic units.}
  \label{tab:cri2_spin_correlations}
  \begin{tabular}{llcc}
    \hline
    Correlation & Displacement & $S=16$ & $S=0$ \\
    \hline
    \multicolumn{2}{l}{Local Cr moment, $\langle\hat{\mathbf S}_i^2\rangle$}
      & 5.23 & 2.36 \\\hline
    \multirow{3}{*}{Intralayer} & $\Delta=(1,0)$ & 3.51 & $-0.21$ \\
                               & $\Delta=(0,1)$ & 3.51 & 0.14 \\
                               & $\Delta=(1,1)$ & 3.51 & 0.53 \\\hline
    \multirow{4}{*}{Interlayer} & $\Delta=(0,0)$ & 3.49 & $-0.70$ \\
                               & $\Delta=(1,0)$ & 3.49 & $-0.70$ \\
                               & $\Delta=(0,1)$ & 3.49 & $-0.70$ \\
                               & $\Delta=(1,1)$ & 3.49 & $-0.70$ \\
    \hline
  \end{tabular}
\end{table}

Table~\ref{tab:cri2_spin_correlations} reports the local Cr spin expectation values and the intralayer and interlayer correlations for the two spin states. The local spin expectation value, $\langle\hat{\mathbf S}_i^2\rangle$, decreases from 5.23 in the maximum-spin state to 2.36 in the singlet, indicating a substantial change in the local spin character.

In the maximum-spin state, all Cr--Cr correlations are positive and nearly independent of the sampled displacement. The intralayer correlations are 3.51, while the interlayer
correlations are 3.49. This behavior is consistent with
the ferromagnetic alignment of the Cr spins in the maximum-spin reference.

The singlet exhibits a different correlation pattern.
All sampled interlayer correlations are negative,
with a value of $-0.70$, indicating antiferromagnetic
correlations between the two layers. In contrast, the intralayer correlations depend on the displacement: $-0.21$, $0.14$, and $0.53$
for $\Delta=(1,0)$, $(0,1)$, and $(1,1)$, respectively. Thus, the singlet combines antiferromagnetic interlayer
correlations with both ferromagnetic and antiferromagnetic intralayer
correlations.

The negative interlayer correlations in our bilayer singlet are qualitatively consistent with the antiferromagnetic alignment between layers predicted by Zhang et al.\ for bilayer \ce{CrI2}.\cite{Zhang2020CrI2}
The change in sign with intralayer displacement likewise provides a qualitative link to bulk \ce{CrI2}, where competing in-plane exchanges have been proposed to explain the helimagnetic order observed by neutron diffraction.\cite{Schneeloch2024CrI2,Yu2026CrI2}

These results demonstrate that periodic multiconfiguration calculations can resolve spatially dependent magnetic correlations in layered materials. However, the spin--spin correlation values are not exchange coupling constants; determining the latter requires mapping the energies of several magnetic states onto an appropriate spin Hamiltonian. Furthermore, the present calculations are restricted to a $2\times2\times1$ mesh and a Cr $3d$ active space. Larger meshes, inclusion of ligand orbitals, and spin--orbit coupling will be necessary to investigate the relationship between the calculated correlations and the experimentally observed helimagnetic ordering.

\section{Conclusion}
In this work, we have developed three complementary methods
for the treatment of strongly correlated periodic systems.
Periodic complete active space self-consistent field
($k$-CASSCF) theory allows us to generate multiconfigurational
wave functions by optimizing both the CI coefficients and
the complex Bloch orbitals while conserving crystal momentum.
Periodic multiconfiguration pair-density functional theory
($k$-MC-PDFT) uses these wave functions to account for
electron correlation beyond the active space.
Periodic atomic valence active space ($k$-AVAS) provides
a systematic procedure for constructing chemically motivated
active spaces across the Brillouin zone.

The $k$-CASSCF implementation exploits translational
symmetry in both the CI calculation and the orbital
optimization. The modular formulation allows different
active-space solvers to be used, as demonstrated here
with deterministic momentum-adapted FCI and DMRG. The combination of these solvers
allows us to investigate the convergence of the
calculated electronic properties with respect to
$\mathbf{k}$-point sampling. For the stretched hydrogen
chain, the band gaps obtained using eight and sixteen
$\mathbf{k}$ points differ by only 0.04~eV within
the active space considered.

The importance of electron correlation beyond the active
space is particularly evident in the transition-metal
systems studied here. For the \ce{[NiO(H2O)4]} chain,
the calculated gap decreases from 8.38 to 3.91~eV
upon going from $k$-CAS to $k$-MC-PDFT. Similarly,
for the \ce{[CaCuO2]} sheet, the gap decreases from
7.33 to 3.66~eV on the $3\times2\times1$
$\mathbf{k}$-point mesh.
These results illustrate the substantial contribution
of dynamical correlation to the electron-addition
and electron-removal energies of these systems.
Further convergence studies and comparisons with
independent correlated methods are needed to establish
the quantitative accuracy of the calculated gaps.

The availability of periodic multiconfigurational wave
functions also allows us to investigate the character
of the charged states and magnetic correlations.
For the \ce{[NiO(H2O)4]} chain, we find that the
lowest-energy electron-removal state does not necessarily
carry significant single-electron spectral weight.
For the \ce{CrI2} bilayer, calculations with an active
space of 40 orbitals reveal antiferromagnetic interlayer
correlations and competing ferro- and antiferromagnetic
intralayer correlations in the singlet state.

The main computational limitation of the present
approach is the growth of the active space with the
number of sampled $\mathbf{k}$ points.
We are interested in developing more scalable periodic
multiconfigurational methods based on the partitioning
of the active space into interacting subspaces, as
in localized active-space approaches.\cite{Hermes2019,King2025}
The periodic CASSCF formulation developed here will
provide reference results for assessing these
approximations, while $k$-AVAS and $k$-MC-PDFT will
allow us to address active-space selection and
dynamical correlation, respectively.

\section*{Data and Code Availability}
The code used in this work is available in the \texttt{mrh} repository
(\url{https://github.com/MatthewRHermes/mrh}).\cite{HermesMRH}
Example scripts are available at
\url{https://github.com/MatthewRHermes/mrh/tree/master/examples}.
The crystal structures used in this work are provided in the Supporting
Information.

\section*{Supporting Information}
The Supporting Information contains derivations of the orbital gradient,
Hessian--vector product, disconnected on-top pair density, and spin--spin
correlations, along with details of the general complex direct-FCI
implementation, computational scaling and memory requirements, and additional
band structures, DMRG energy extrapolations, and electron-addition and
electron-removal transition weights.

\section*{Acknowledgments}
B.J. acknowledges partial support from the Weldon G. Brown Fellowship
of the Department of Chemistry at the University of Chicago and from the
National Science Foundation under Grant Nos. OAC-2513475 and CHE-2435218.
M.R.H. and L.G. acknowledge support from the Computational Chemical
Sciences Program under Award No. DE-SC0023382, funded by the Chemical
Sciences, Geosciences, and Biosciences Division of the Office of Basic
Energy Sciences at the U.S. Department of Energy.
The authors thank the University of Chicago Research Computing Center
for providing computational resources for this work.

The authors used Claude (Anthropic) to assist with manuscript editing.
They reviewed all content and take full responsibility for it.

\bibliography{references}

\end{document}